\documentclass[aps,reprint,superscriptaddress,amsmath,amssymb,floatfix]{revtex4-2}

\usepackage{graphicx}
\usepackage{xcolor}
\usepackage{mathtools}
\usepackage{booktabs}
\usepackage[colorlinks=true,linkcolor=blue,citecolor=blue,urlcolor=blue]{hyperref}

\newcommand{\bP}{\mathbf P}
\newcommand{\bM}{\mathbf M}
\newcommand{\bv}{\mathbf v}
\newcommand{\bq}{\mathbf q}
\newcommand{\bk}{\mathbf k}
\newcommand{\br}{\mathbf r}
\newcommand{\bx}{\mathbf x}
\newcommand{\bJ}{\mathbf J}
\newcommand{\hq}{\hat{\mathbf q}}
\newcommand{\he}{\hat{\mathbf e}}
\newcommand{\hk}{\hat{\mathbf k}}
\newcommand{\hz}{\hat{\mathbf z}}
\newcommand{\hx}{\hat{\mathbf x}}
\newcommand{\hy}{\hat{\mathbf y}}
\newcommand{\Pperp}{\mathcal P_\perp}
\newcommand{\cc}{\mathrm{c.c.}}
\newcommand{\divP}{(\nabla\cdot\bP)}
\newcommand{\curlP}{(\nabla\times\bP)}
\newcommand{\panellabel}[1]{{\fontfamily{phv}\selectfont\footnotesize(#1)}}

\begin{document}

\title{Self-organized cell flows recorded in the microstructure of tooth enamel}

\author{Pearson W. Miller}
\email{Contact author: pwmiller@ucsd.edu}
\affiliation{Department of Mathematics, University of California San Diego, La Jolla, California 92093, USA}
\author{Zongxin Yu}
\affiliation{Department of Mathematics, University of California San Diego, La Jolla, California 92093, USA}
\author{Mackie C. O'Hara}
\affiliation{Department of Biology, Ball State University, Muncie, Indiana 47306, USA}

\date{\today}

\begin{abstract}
Tooth enamel possesses a unique microstructural organization that enables multiyear cell migration trajectories to be extracted directly from histological measurements. In humans and other large mammals, these trajectories exhibit complex collective behavior, forming bands of alternating orientational order, a pattern
that toughens the tooth against fracture. We propose a minimal continuum model in which the bands emerge as a self-organized active flow of epithelial cells, arising from competition between polarity-driven motion and spatial coupling.  Fitted to cell flows reconstructed from
synchrotron tomography of molar enamel of four carnivores (a lion, a snow leopard, an African wild dog, and a gray wolf), the model reproduces the direction and large-scale structure of the measured flow. Further, we show that it offers a unified, qualitative account of a range of patterns reported in the empirical literature, including straight, zigzag, and reoriented bands.
\end{abstract}

\maketitle

\section{Introduction}\label{sec:intro}

Understanding the collective motion of cells requires the ability to measure and analyze their trajectories over time. For this reason, high-precision live imaging has long been the gold standard. Modern methods now provide hours of precise cell tracking in systems amenable to confocal microscopy~\cite{Streichan2018}. The accessibility of this data has in turn motivated the development of increasingly accurate theories of collective cell behavior that draw on active matter physics~\cite{AlertTrepat2020}.  However, live imaging is not feasible for all systems, especially organogenesis in large vertebrates, and for such systems other lenses into cell kinematics are needed. In this paper, we illustrate one such alternative, arguing that the histological data stored within mammalian tooth enamel provides a unique setting for the study of self-organized tissue flows over time scales of months and years. 

\begin{figure*}
\centering
\newsavebox\figOneB\newsavebox\figOneC
\sbox\figOneB{\includegraphics{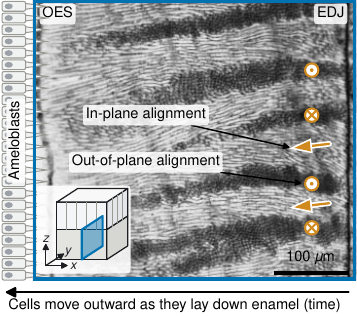}}%
\sbox\figOneC{\includegraphics{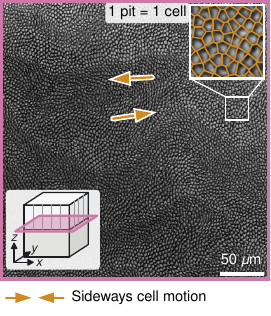}}%
\definecolor{planeB}{HTML}{0072B2}\definecolor{planeC}{HTML}{CC79A7}%
\begin{tabular}{@{}l@{\hspace{0.015\textwidth}}l@{\hspace{0.015\textwidth}}l@{}}
\panellabel{a} & \panellabel{b} & \panellabel{c}\\
& \parbox[b]{\wd\figOneB}{\centering\fontfamily{phv}\selectfont\footnotesize\color{planeB} Longitudinal section (side view)}
& \parbox[b]{\wd\figOneC}{\centering\fontfamily{phv}\selectfont\footnotesize\color{planeC} Tangential section (top view)}\\[2pt]
\raisebox{\dimexpr\ht\figOneB-\height\relax}{\includegraphics[height=0.264\textwidth]{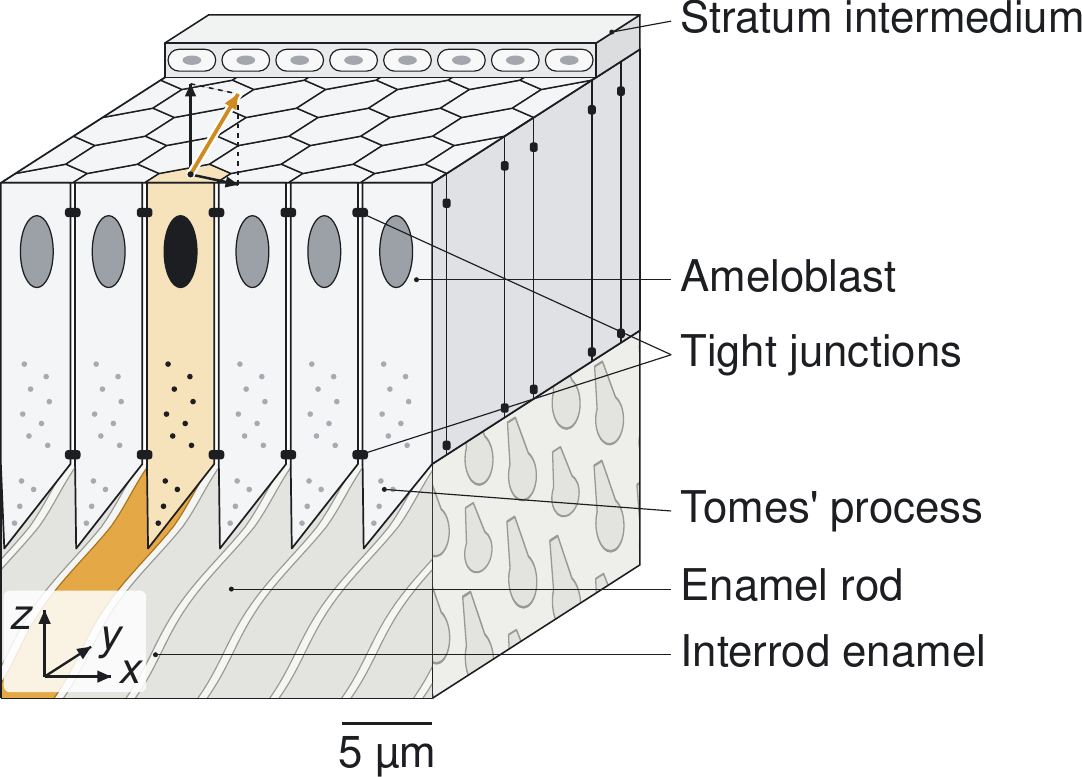}} &
\usebox\figOneB &
\usebox\figOneC
\end{tabular}
\caption{Ameloblasts and enamel rod decussation.
(a)~The ameloblast layer and the rods it lays down; each rod is the track of one cell. Orange arrow: velocity of the
highlighted cell, with its outward ($z$) and in-plane parts. The insets of (b) and (c) show the section planes on this
block.
(b)~Hunter--Schreger bands in a longitudinal ground section of a dog canine (light micrograph). The cells moved from
the enamel--dentin junction (EDJ) to the outer enamel surface (OES). In the light bands they moved within the section
plane (arrows); in alternate dark bands they moved out of ($\odot$) or into ($\otimes$) the page. Adapted from Fig.~3 of
Y.~Hanaizumi, T.~Maeda, and Y.~Takano, Three-dimensional arrangement of enamel prisms and their relation to the
formation of Hunter--Schreger bands in dog tooth, \href{https://link.springer.com/journal/441}{Cell and Tissue Research}
\textbf{286}, 103 (1996), Springer Nature~\cite{Hanaizumi1996}; reproduced with permission from SNCSC. This panel is not
covered by the open-access license of this article.
(c)~The same bands in the tangential plane: surface of developing dog enamel after removal of the cells (scanning
electron micrograph, contrast reversed). Each pit is the imprint of one Tomes' process (inset: pits with a Voronoi
tiling of their centers). Belts of similarly inclined pits alternate; these belts are the bands of
(b)~\cite{Hanaizumi2010}. Modified from Ref.~\cite{Hanaizumi2010}, Fig.~8. Orange symbols and arrows in (b) and (c)
are schematic: the sign of the motion in each band is not determined from the micrographs.
}
\label{fig:biology}
\end{figure*}

Enamel is the hardest tissue in the human body~\cite{Lacruz2017} and forms the white outer layer of mammalian teeth. It is laid down by accretive surface growth: a monolayer of secretory epithelial cells, the ameloblasts, moves outward from an inner boundary at the enamel--dentin
junction (EDJ), depositing enamel in its wake~\cite{Lacruz2017,Nanci2013}.  Each ameloblast lays down a single
enamel rod, a column of hydroxyapatite crystallites, through an organelle at its tip known as the Tomes'
process~\cite{Skobe2006}. Each rod extends unbroken through the entire depth of the enamel layer, and therefore exactly traces the path of the cell that made
it~\cite{Bartlett2011} [Fig.~\ref{fig:biology}(a)]. Once secretion ends, the ameloblasts are lost and the enamel is never
remodeled~\cite{Lacruz2017,Nanci2013}. Further, regular striations along each rod, believed to reflect coupling of secretion to the circadian clock,  mark the daily progress of the
cell~\cite{Dean1987,Antoine2009,Smith2008}. A finished tooth is thus a permanent record of the trajectory of every cell
in the secretory layer, resolved to micrometers in space and to days in time, over the full period of crown
formation (several years for permanent human teeth and at least several months for deciduous teeth)~\cite{Smith2008,GuatelliSteinberg2016}. This data is directly accessible through imaging: polarized light microscopy shows the rod orientations in a section, and micro-computed tomography allows the rod trajectories to be reconstructed in three dimensions.

What the record shows is a striking pattern. In many mammals the rods are not parallel: they decussate, that is, they
cross one another on their way to the outer enamel surface~\cite{KoenigswaldSander1997}. In humans and other large mammals
the crossing is organized into mesoscopic domains (tens to hundreds of micrometers wide) known as Hunter--Schreger bands (HSBs), which
appear in longitudinal sections under polarized light as alternating light and dark stripes [Fig.~\ref{fig:biology}(b)]. At the developing
enamel surface they appear as belts of ameloblasts whose Tomes' processes lean in the same direction, with the
direction alternating from belt to belt [Fig.~\ref{fig:biology}(c)]~\cite{Hanaizumi2010}. Kinematically, these bands correspond to
groups of cells sliding past each other within the plane of the cell monolayer while the whole layer moves
outward~\cite{Boyde1967,Osborn1970}. This patterned flow has a mechanical function in the finished tooth: decussation deflects, bridges, and arrests cracks, giving enamel much of its fracture
resistance~\cite{Bajaj2009,Lawn2010,Chai2009}. Indeed, in many species and tooth types, the band pattern is most pronounced where chewing loads are
highest~\cite{Lynch2010}, and its evolution across mammals tracks diet~\cite{Koenigswald1987,Rensberger1980}.

Quasi-periodic stripes of epithelial cells that migrate in coherent, alternating directions are unusual. The familiar forms of
collective cell motion are of other kinds: in convergent extension neighboring cells intercalate and the tissue narrows and
lengthens~\cite{Streichan2018}, while in polarized collective migration the cells typically move together in a common direction, as in a
flock~\cite{AlertTrepat2020}. Opposed motion of neighboring cells within one sheet has been reported in only a few systems,
and in most of them it follows from an imposed geometry: for instance, elongated cells confined to a narrow stripe develop a shear flow, with the
cells at the two edges moving in opposite directions~\cite{Duclos2018}. Likewise, epithelial cells on a substrate with parallel microgrooves
organize into long lanes that migrate in alternating directions along the grooves~\cite{Lacroix2024}. The ameloblast layer has no evident analog of such an imposed geometry.   

\begin{figure*}
\centering
\begin{tabular*}{\textwidth}{@{}l@{\extracolsep{\fill}}l@{\extracolsep{\fill}}l@{}}
\panellabel{a} & \panellabel{b} & \panellabel{c}\\[1pt]
\includegraphics[height=0.31\textwidth]{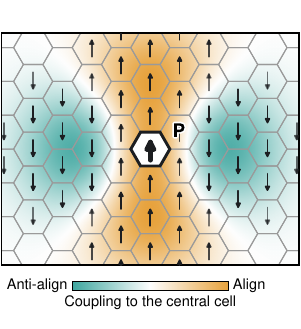} &
\includegraphics[height=0.31\textwidth]{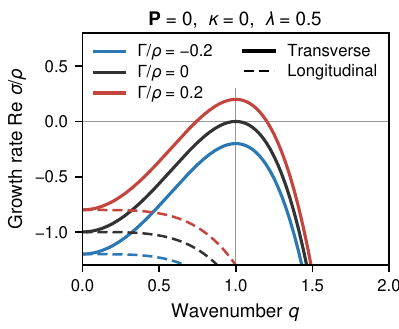} &
\includegraphics[height=0.31\textwidth]{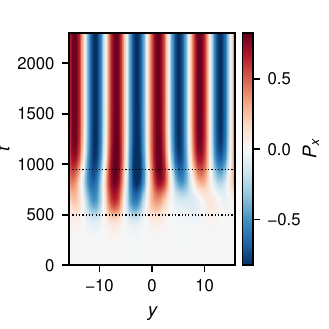}
\end{tabular*}\\[4pt]
\includegraphics[width=\textwidth]{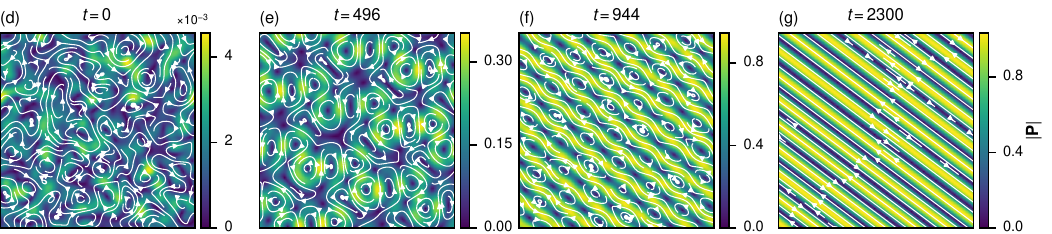}
\caption{The model. (a)~Ingredients. Each cell has an in-plane polarity $\bP$ that sets its preferred direction of
motion (central cell). The polarities of neighboring cells are coupled (color): they align at short range and
head-to-tail, and antialign side by side, so the arrangement that the coupling favors around the central cell (thin
arrows) is a set of bands moving in alternate directions. The kernel drawn is an illustration
(SM, Sec.~\ref{sec:kernel}).
(b)~Linear stability of $\bP=0$ for the lowest-order model~\eqref{eq:LambdaSigma} at $\kappa=0$, $\lambda=0.5$:
growth rates $\sigma_\perp/\rho=\Gamma/\rho-\Lambda(q)$ (transverse, divergence-free, solid) and
$\sigma_\parallel/\rho=\Gamma/\rho-\Sigma(q)$ (longitudinal, dashed) from Eq.~\eqref{eq:spectrum}, for
$\Gamma/\rho=T_0/T_g=-0.2$, $0$, $0.2$ [with $T_g$ of Eq.~\eqref{eq:eom-phys} negative below threshold]. (c)~Kymograph of the run in (d)--(g): $P_x$ along the line through the box center parallel to $y$ against time;
dotted lines mark the snapshot times of (d)--(g). (d)--(g)~Pattern
formation from a small random perturbation of $\bP=0$ in a numerical
solution of Eq.~\eqref{eq:eom} for the lowest-order model at $\Gamma=0.0125$, $\rho=3$ ($\rho\Gamma=0.0375$),
below the stripe--square threshold $\Gamma_c$ of Sec.~\ref{sec:selection}, in a doubly periodic box of side $10\pi$. Snapshots at
$t=0$, 496, 944, and 2300 (units of $T_a$); the pattern is stationary
at the last time. Color: $|\bP|$ in units of $P_s$ (scale per panel); white lines: streamlines of $\bv$.
Movie~1 (SM) shows the whole run.
}
\label{fig:model}
\end{figure*}
Just as prior active matter research offers few precedents for this class of patterning, existing tooth data is inconclusive about the mechanism that produces it. The molecular evidence is sparse and comes mostly from rodents. In the mouse incisor, lineage tracing shows that groups of comoving cells derive from clones and that the orientation of the flow is linked to cell division~\cite{Rakultsev2026}. 
Standard planar cell polarity proteins are localized asymmetrically around the Tomes' processes of rat ameloblasts, which
has led to the proposal that planar polarity signaling steers the cells~\cite{Nishikawa2015}. Planar polarity is best
known for aligning neighboring cells, but an in-plane polarity can also alternate from one cell to the next as in antiferromagnets, for instance along rows of cells in the epithelium that forms the eggshell appendages of the fruit fly~\cite{osterfield}. Loss of decussation
has been observed in mouse mutants with defects in cytoskeletal components required for ameloblast movement~\cite{Bartlett2011,Guan2016}, including one in which the
tight junctions that let adjacent rows move in opposite directions fail to remodel~\cite{Duverger2026}. The one existing model of decussation is a discrete-cell simulation of the mouse incisor in which each cell moves in response to the strain produced by the relative motion of its neighbors~\cite{Cox2013}. Our approach differs in that it is a continuum theory, is posed for the banded patterns of large mammals, and is compared with measured cell trajectories. A common limitation of the rodent studies is that tooth development in rodents differs substantially from that in large mammals. Rodent incisors grow continuously, and their ameloblasts are supplied without end by a progenitor population; teeth of large mammals have no such supply, so direct extrapolation between these systems is uncertain.

Although the mechanism remains unidentified, all observations and proposals in the HSB literature share one idea: patterning of orientational order arises spontaneously from competition between local cell--cell interactions (as opposed to, for instance, directional cues established by long-range morphogen gradients). 

Our principal goal in this work is to formalize this idea as a minimal continuum theory and to show that it is consistent with a range of observed patterns in ameloblast motion.  The model defined in the next section follows the standard form of continuum theories of dry polar active matter~\cite{Vicsek1995,TonerTu1995,Marchetti2013,Chen2015}. Lacking a detailed molecular mechanism, we adopt a phenomenological description in which each cell carries a
polarity that sets the preferred migration direction within the two-dimensional monolayer, and in which the spatial coupling of the polar order parameter favors symmetry breaking at a finite wavelength.  This approach yields a continuum theory with few parameters, whose regimes of nonuniform flow are counterparts of the HSBs. We report three results. First, fitted to cell flows reconstructed from synchrotron tomography of carnivore molar enamel, the model reproduces the direction of the measured flow. Second, near the onset of the instability, the transport of the polarity by the flow selects stripes over square vortex lattices. Third, the instabilities of these stripes produce zigzag bands and a rotation of the bands by $90^\circ$, both of which have qualitative counterparts in the enamel of some mammals.

The paper is organized as follows. Section~\ref{sec:model} states the continuum model and the assumptions that fix its
form. Section~\ref{sec:data} compares the model with the data: it reconstructs the flow of the ameloblast layer from the
synchrotron data of Refs.~\cite{Guillen2026,NRDSdata} and fits the model to it. Section~\ref{sec:wnl} then analyzes the
model to understand the patterns it forms: the selection and stability of stripes near onset, and the states far from
onset.

\section{Model}\label{sec:model}

We describe the epithelial monolayer by a polarity field $\bP(\bx,t)$, an in-plane vector, normal to the direction of enamel growth, that gives the direction in which the cells
at $\bx$ move within the layer. Its magnitude is a dynamical variable. The form of the model follows from three
assumptions.

(i)~\emph{Self-propulsion in a confluent layer.} Cells self-propel along their polarity, with speed $w$ per unit
polarity, and a confluence pressure holds the density fixed. The cell flow is then the divergence-free part of
$w\bP$,
\begin{equation}
\bv=w\,\Pperp[\bP],\qquad\nabla\cdot\bv=0,
\label{eq:velocity}
\end{equation}
where $\Pperp$ is the Leray projector. The outward motion of the monolayer, and the associated growth of the enamel surface, are taken to be uniform and are not modeled; the model describes only the motion within the layer. 

(ii)~\emph{The polarity is carried by the cells.} The polarity is a per-cell quantity, so it is advected by $\bv$ with
unit coefficient, and it rotates at the local rotation rate $\omega/2$ of the flow, $\omega=\nabla\times\bv$, as a
rigid sphere does in a viscous flow~\cite{Jeffery1922}. The coefficient $\tfrac12$ is fixed by requiring that a rigid
rotation of the sheet rotates the polarity with it. We include no coupling of the polarity to the
strain rate of the flow (no flow alignment~\cite{Marchetti2013}): the polarity is an internal preferred direction of the
cell and not a material line element, so it turns with the cell sheet, but deforming a cell does not stretch or
reorient it.

(iii)~\emph{The coupling between cells is isotropic and mirror symmetric.} In the absence of flow, the polarity evolves
under a linear operator $\mathcal L$ with these symmetries, which describes the coupling between the polarities of
neighboring cells, and a local cubic saturation.

Together, (i)--(iii) give the equation of motion [Fig.~\ref{fig:model}(a)]: the polarity, followed along the cell flow and rotating with it,
changes by the local growth and cubic saturation of its magnitude and by the coupling to its neighbors:
\begin{multline}
\partial_t\bP+(\bv\cdot\nabla)\bP-\tfrac12\,\omega\,\hz\times\bP\\
=\frac1{T_g}\Big(1-\frac{|\bP|^2}{P_s^2}\Big)\bP-\frac1{T_0}\,\mathcal L\bP .
\label{eq:eom-phys}
\end{multline}
Here $\hz$ is the unit normal to the layer. The equation has two time scales, the growth time $T_g$ and the coupling
time $T_0$, and a polarity scale $P_s$; their meaning is made precise below.
Any isotropic, mirror-symmetric linear operator on a planar vector field is diagonal in the longitudinal/transverse
basis: for a plane wave $\bP=(P_\parallel\hq+P_\perp\hz\times\hq)e^{i\bq\cdot\bx}$,
\begin{equation}
\mathcal L\bP=\Big[\Sigma\Big(\frac q{q_*}\Big)P_\parallel\hq+\Lambda\Big(\frac q{q_*}\Big)P_\perp\hz\times\hq\Big]e^{i\bq\cdot\bx},
\label{eq:symbols}
\end{equation}
with two real functions of $q=|\bq|$, the longitudinal symbol $\Sigma$ and the transverse symbol $\Lambda$. For a
coupling of finite range the two coincide at $q=0$. We consider the case in which the transverse symbol has a
nondegenerate minimum at a finite wavenumber $q_*$ and the longitudinal symbol lies above that minimum at all $q$, and
we normalize $\Lambda(1)=0$ and $\Lambda(0)=\Sigma(0)=1$. Then $1/T_g$ is the growth rate of the critical transverse
mode ($T_g>0$ above threshold), $T_0$ is the decay time of uniform polarity at threshold, and $P_s$ is the
polarity at which the cubic term balances the linear one, so that $1/T_g$ is also the rate at which the polarity
magnitude relaxes toward $P_s$. The first instability of $\bP=0$ is in the transverse
(divergence-free) channel: the unstable modes are sliding bands and not splay.

Symmetry alone would allow more terms at the same order. A general polar theory of the Toner--Tu type has three
convective nonlinearities, $(\bP\cdot\nabla)\bP$, $\bP(\nabla\cdot\bP)$, and $\nabla|\bP|^2$, with independent
coefficients~\cite{TonerTu1995,Marchetti2013}, and a polar field in a flow generally couples to the strain rate.
Assumptions (i) and (ii) leave the transport with no free coefficient other than $w$. A model of interacting cells
with Eq.~\eqref{eq:eom-phys} as its noise-free mean-field limit is given in the Supplemental Material (SM), Sec.~\ref{sec:kernel}; the
results below do not depend on it, but it motivates our choice of model terms.

As an added simplification, we keep $\mathcal L$ to fourth order in gradients. With the normalization above, the
transverse symbol is then the Swift--Hohenberg one~\cite{SwiftHohenberg1977} and the longitudinal symbol has two
coefficients,
\begin{equation}
\Lambda(q)=(1-q^2)^2,\qquad \Sigma(q)=1+2\kappa q^2+\lambda q^4,
\label{eq:LambdaSigma}
\end{equation}
with $\kappa\ge0$ and $0<\lambda<1$. The lower bounds give $\Sigma\ge1$; $\lambda<1$ is the range of the microscopic
realization with a head-to-tail coupling (SM, Sec.~\ref{sec:kernel}). Near $q=1$ the transverse symbol is the generic form of a
nondegenerate minimum, and this is the only part of $\Lambda$ that enters the weakly nonlinear analysis. The
analytical results below are stated for general $\Sigma$. In all numerical solutions we set $\kappa=0$
and $\lambda=0.5$, so that $\Sigma(q)=1+q^4/2$; in the fits to enamel data (Sec.~\ref{sec:data}) $\kappa$ and $\lambda$ are free parameters
within the ranges above. The closest relatives of this theory are the
Swift--Hohenberg-type models of dense bacterial suspensions~\cite{Wensink2012,Dunkel2013,DunkelNJP2013,Heidenreich2016,Oza2016}, in which
an instability at a finite wavelength, combined with the self-advection of an incompressible polar field, produces
vortex lattices and mesoscale turbulence~\cite{James2018}.

Above threshold, the model has four scales: $T_0$, $T_g$, and $P_s$ of Eq.~\eqref{eq:eom-phys} and the advection time
\begin{equation}
T_a=\frac1{q_*wP_s},
\label{eq:times}
\end{equation}
the time for a cell moving at speed $wP_s$ to slide through one radian of pattern phase. With $\bx\to\bx/q_*$,
$t\to T_at$, $\bP\to P_s\bP$, and $\bv\to wP_s\bv$, the
transport coefficient becomes 1, and Eqs.~\eqref{eq:velocity}--\eqref{eq:eom-phys} become
\begin{equation}
\begin{gathered}
\partial_t\bP=\Gamma\big(1-|\bP|^2\big)\bP-\rho\,\mathcal L\bP-(\bv\cdot\nabla)\bP+\tfrac12\,\omega\,\hz\times\bP,\\
\bv=\Pperp[\bP],
\end{gathered}
\label{eq:eom}
\end{equation}
with two rates in units of $1/T_a$, the relaxation rate $\Gamma$ of the polarity magnitude, which is also the growth rate of
the critical mode, and the damping rate $\rho$ of off-critical modes,
\begin{equation}
\Gamma=\frac{T_a}{T_g},\qquad \rho=\frac{T_a}{T_0}.
\label{eq:groups}
\end{equation}
The operator $\mathcal L$ now has the symbols $\Lambda(q)$ on transverse and $\Sigma(q)$ on longitudinal fields. For the
lowest-order symbols~\eqref{eq:LambdaSigma},
$\mathcal L\bP=(\nabla^2+1)^2\bP-2(1+\kappa)\nabla\divP+(\lambda-1)\nabla\nabla^2\divP$. The parameters are
$\Gamma$, $\rho$, $\kappa$, and $\lambda$.

\begin{figure*}
\centering
\includegraphics[width=\textwidth]{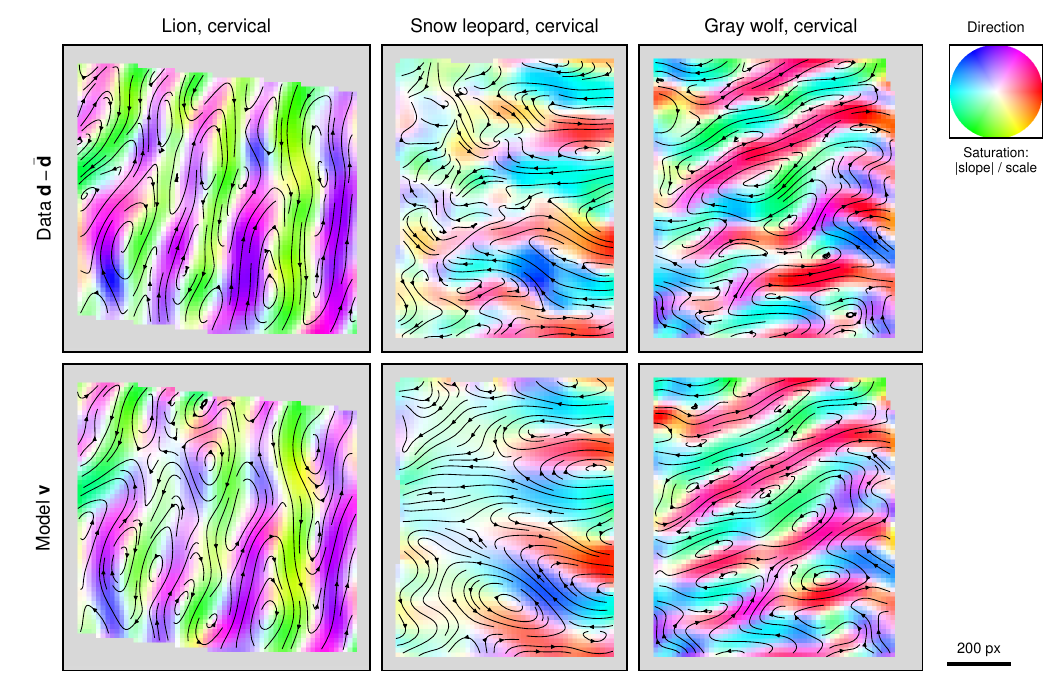}
\caption{Comparison of the model with enamel data. Columns: lion, snow leopard, and gray wolf, cervical molar
enamel, each at mid-depth of the fitted range. Rows: measured rod-direction field $\mathbf d$ (32~px kernel) and model
field $\bv$ from the PDE-constrained fit (SM, Sec.~\ref{sec:pdefit}), both with the mean slope $\bar{\mathbf d}$ of the
sample removed ($\mathbf d-\bar{\mathbf d}$ shown).
Color: hue gives the direction and saturation the magnitude of the in-plane slope, on one scale per sample (95th
percentile of $|\mathbf d-\bar{\mathbf d}|$: 0.51, 0.47, and 0.35~px/slice); gray is outside the compared cells. Black lines:
streamlines of $\mathbf d-\bar{\mathbf d}$ (data) and $\bv$ (model). All panels are at the same magnification.
Movies~4--6 (SM) show the same comparison, with the residual $\bv+\bar{\mathbf d}-\mathbf d$, at every fitted level for the lion, snow leopard, and wolf samples, and Movies~7--12 for the other samples of SM Table~\ref{tab:pdefit}.
}
\label{fig:data}
\end{figure*}
By Eq.~\eqref{eq:symbols}, the growth rates of transverse and longitudinal plane waves are
\begin{equation}
\begin{gathered}
\sigma_\perp(q)=\Gamma-\rho\Lambda(q),\qquad \sigma_\parallel(q)=\Gamma-\rho\Sigma(q).
\end{gathered}
\label{eq:spectrum}
\end{equation}
Onset is at $\Gamma=0$, $q=1$. Above it
the unstable band is $\Lambda(q)<\Gamma/\rho$; since $\Lambda\simeq4(q-1)^2$ near $q=1$, this is the annulus
$|q-1|<[\Gamma/(4\rho)]^{1/2}$, and the longitudinal channel is damped at all $q$ for $\Gamma<\rho$
[Fig.~\ref{fig:model}(b)]. In a numerical solution started from a small random perturbation
of $\bP=0$ [Fig.~\ref{fig:model}(c)--(g)], the pattern grows near the critical wavenumber and saturates into stationary
stripes, whose orientation is set by the perturbation. All numerical solutions are on periodic domains; the numerical
methods are described in SM, Sec.~\ref{sec:numerics}.

\section{Comparison with enamel data}\label{sec:data}

In this section, we compare the model quantitatively with measured flow fields. Our goal is to show that a self-organized active flow is a plausible explanation for the patterning seen in HSBs.  We draw on published sources: nine samples from the synchrotron micro-CT data of  molar enamel of
Refs.~\cite{Guillen2026,NRDSdata} (methods in Refs.~\cite{Guo2024,Marsico2024}), from four animals, one each of lion, snow leopard, African wild dog, and gray wolf (SM Table~\ref{tab:pdefit}). These samples provide a three-dimensional reconstruction of the enamel layer at single-rod resolution. For each sample, we segment one simply connected enamel
domain, band-pass the intensity at the rod scale, and take the rod centers (maxima of the band-passed intensity) as rod
cross-sections. Linking these slice to slice and fitting lines over a sliding window of slices gives local estimates of the rod slope $(dx/dz,dy/dz)$, which a Gaussian kernel (16, 32, or 64 pixels, px) turns into a field $\mathbf d(x,y,z)$ on a 16~px grid,
as in the kernel coarse-graining of particle data of Ref.~\cite{Supekar2023} (SM, Sec.~\ref{sec:dataprep}).

The $z$ axis of these samples is approximately along the growth direction of the enamel, normal to its surface, so depth serves as a proxy for time. The field $\mathbf d$ is therefore identified with the advecting velocity $\bv=w\Pperp[\bP]$ of
Eq.~\eqref{eq:velocity}, up to a depth--time conversion factor; $\bP$ itself is not observed. This assumes a secretion rate that is uniform over the fitted depth range; all fitted times are therefore in units of slices. The daily growth lines along the rods could calibrate the conversion. The isochronal surfaces of the enamel layer, recorded histologically as the striae of Retzius, have not been measured in these samples. As an \textit{ad hoc} correction against misalignment of the $z$ axis, we subtract the mean slope of each sample from the measured field (SM,
Sec.~\ref{sec:dataprep}), which amounts to viewing the data in a uniformly moving frame. This assumes that the mean slope reflects a tilt of the scan axis rather than a mean motion of the cells. Histological measurements on longitudinal sections could assess the actual net drift, but, to our knowledge, no such data exists.

The model assumes that $\bv$ is divergence-free, as for a confluent cell layer at fixed density, and the measured fields are approximately consistent
with this assumption. A Hodge decomposition~\cite{Bhatia2013} of the measured field in each slice (gradient, rotational, and
harmonic parts with homogeneous boundary conditions on the largest valid rectangle) gives a divergence share (median over slices) of 4.7\%,
5.3\%, and 2.4\% of the squared norm in the lion, snow leopard, and wolf samples (Fig.~\ref{fig:data}) and a ratio of
the divergence share to the curl share of 0.06, 0.10, and 0.04, at the 32~px kernel (SM, Sec.~\ref{sec:dataprep}). 

We fit Eq.~\eqref{eq:eom} by PDE-constrained optimization (SM, Sec.~\ref{sec:pdefit}). The
model, discretized on a staggered grid~\cite{HarlowWelch1965}, is imposed as an exact constraint from one depth level to the next. The unknowns are the initial state, the boundary values at
every level, and, for each sample, six parameters that are constant over the fitted volume: the length scale $1/q_*$, the
times $T_0$, $T_g$, and $T_a$ (or equivalently $1/q_*$, $T_0$, $\Gamma$, and $\rho$), and $\kappa$ and $\lambda$, within the
ranges of Eq.~\eqref{eq:LambdaSigma}. The boundary values are unknowns because each sample is a piece of a larger layer whose surroundings are not observed; a penalty ties them to the measured field, and the agreement reported below is evaluated only on the interior cells, where the model equation is imposed. A second, quadratic penalty
on $T_0$, $T_g$, and $T_a$, each relative to the depth span of the fitted levels, keeps the three times short compared with that
span, so that the fitted dynamics act within the observed depth range; no other constraint is placed on the parameters.

The fitted model reproduces the direction of the measured flow. We quantify this by the direction
agreement $A$, the mean cosine of the angle between the model velocity $\bv$ and the measured field $\mathbf d$,
weighted by $|\mathbf d|^2$ ($A=1$ for parallel fields, $A=0$ for no agreement on average; SM,
Sec.~\ref{sec:pdefit}). Over the fitted depth range $A$ is 0.95 (lion), 0.88 (snow leopard), and 0.93 (wolf)
(Fig.~\ref{fig:data}), and 0.86--0.95 over all nine samples (SM Table~\ref{tab:pdefit}); on single depth levels it
stays above 0.79 in these three samples and above 0.70 in all nine (SM Fig.~\ref{fig:direction}). The rms error of $\bv$ relative to $\mathbf d$, which combines errors in direction and in magnitude, is 0.41, 0.56, and 0.51 in the three samples and 0.41--0.59 over all nine. Pointwise scores of this kind are known from the verification of weather forecasts to be large for fields with fine spatial structure even when the pattern is reproduced: a feature of the correct shape that is slightly displaced counts as an error twice, where it is missing and where it appears~\cite{Gilleland2009}. We therefore take $A$ as the primary measure of agreement.

We interpret these fits as evidence that the self-organized patterning hypothesis is plausible. Two limitations of the current analysis qualify this. First, the fitting problem is poorly conditioned and converges slowly, which led us to adopt a pragmatic stopping criterion: fits were stopped once the error decreased by less than 2\% over 20 iterations rather than at convergence. The fits are therefore not optima but ``good enough'' solutions. The largest source of this difficulty is likely that the fitted measurements do not reach the EDJ, where the pattern starts. The measured flow fields therefore lack the initial transient, which would strongly constrain the fit. Second, the available samples generally span only a few wavelengths of the pattern, which limits how well the fit can constrain its long-range correlations. These limitations could be overcome by future large-scale histological studies, but at present they prevent precise parameter estimation. For this reason, we do not interpret the fitted parameter values (SM Table~\ref{tab:pdefit}) or place the samples on the stability diagrams of Sec.~\ref{sec:wnl}. 

\section{Pattern selection and stability}\label{sec:wnl}

\begin{figure*}
\centering
\includegraphics[width=\textwidth]{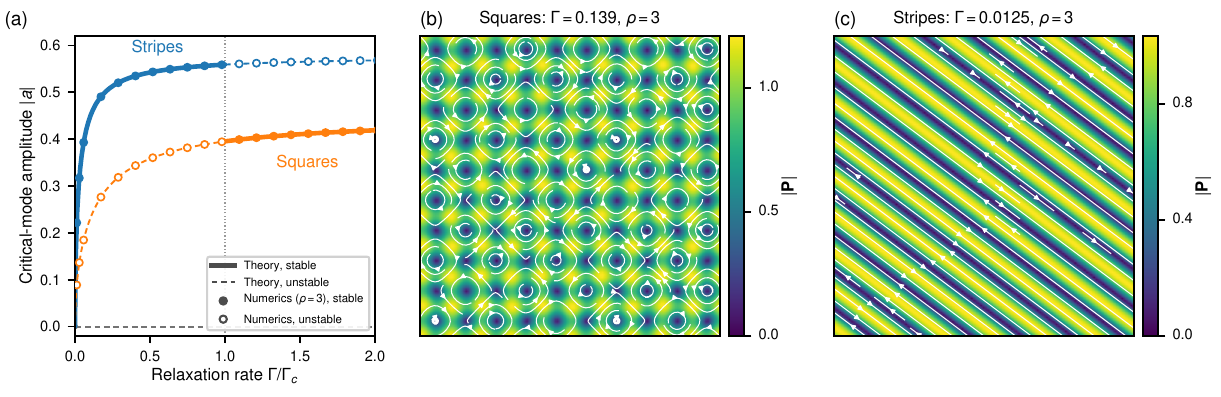}
\caption{Stripes and squares near onset. (a)~Bifurcation diagram at the critical wavenumber for the lowest-order model at $\kappa=0$, $\lambda=0.5$: amplitude
$|a|$ of the critical modes, $\bP=2a\hy\cos x$ for stripes and $\bP=2a(\hy\cos x-\hx\cos y)$ for squares, against the
relaxation rate $\Gamma/\Gamma_c$. Lines: leading-order theory, $|a|^2=\Gamma/\chi_s$ (stripes) and
$|a|^2=\Gamma/[\chi_s+\chi(\pi/2)]$ (squares), which depend on $\Gamma$ and $\rho$ only through $\rho\Gamma$; thick
solid where stable, thin dashed where unstable; gray: $\bP=0$. Both branches bifurcate from $\bP=0$ at $\Gamma=0$ and exchange
stability at $\Gamma=\Gamma_c$ [Eq.~\eqref{eq:threshold}; dotted]. Markers: numerical steady states of Eq.~\eqref{eq:eom} with
wavenumber 1 on the unbounded plane at $\rho=3$, filled where
stable to the critical modes (stripes: the perpendicular mode; squares: all modes of one square cell except
translations).
(b),~(c)~Stable numerical steady states of
Eq.~\eqref{eq:eom} in a doubly periodic box of side $10\pi$, reached by time-dependent solutions: (b)~squares at $\Gamma=0.139$, $\rho=3$
[$\Gamma/\Gamma_c=3.0$, beyond the range of panel (a)], from a square lattice with small noise; (c)~stripes at $\Gamma=0.0125$, $\rho=3$
($\Gamma/\Gamma_c=0.27$), the state reached by the run of Fig.~\ref{fig:model}. Color: $|\bP|$; white lines:
streamlines of $\bv$. Numerical methods and the agreement between the numerical and leading-order amplitudes:
SM, Sec.~\ref{sec:numerics}.
}
\label{fig:wnl}
\end{figure*}
We now analyze the model, both to better understand pattern formation under its dynamics and to make additional qualitative comparisons with observations. The main task is to show that stripes exist and are selected, in contrast to vortex lattices, turbulence, or other standard phases of models of this type. Stripes matter because human teeth generally exhibit well-ordered, stripe-like HSBs, whereas the carnivore teeth examined in the previous section typically feature undulating, potentially disordered HSBs, a pattern that has been associated with the high loads of a carnivorous diet~\cite{Ferretti2007}. We start with a weakly nonlinear analysis about the onset of the instability, which yields the amplitude equations of the critical modes
(Sec.~\ref{sec:ampeq}). These provide a criterion for pattern selection between stripes and square vortex lattices (Sec.~\ref{sec:selection}). We then consider the standard modulational instabilities of stripes---Eckhaus, zigzag, and cross-roll---and construct the corresponding stability (Busse) balloon near onset (Sec.~\ref{sec:modulated}). Finally, we extend the analysis numerically far from onset, where we find active turbulence and flocking (Sec.~\ref{sec:far}).

\subsection{Onset and amplitude equations}\label{sec:ampeq}
The weakly nonlinear expansion is in $\Gamma/\rho\ll1$ at fixed $\rho\Gamma$ (SM, Sec.~\ref{sec:harmonics}). In
the units of Eq.~\eqref{eq:eom} the leading field is $O(1)$, and the smallness is in the slaved harmonics. By
Eq.~\eqref{eq:spectrum}, $\bP=0$ loses stability at $\Gamma=0$ to divergence-free modes on the unit circle,
$\bP_1=\sum_ja_j\he_je^{i\bq_j\cdot\bx}+\cc$ with $|\bq_j|=1$ and $\he_j=\hz\times\bq_j$
[Fig.~\ref{fig:model}(b)]. Although the transport term breaks $\bP\to-\bP$, the quadratic forcing it produces on the
critical modes is purely longitudinal. It therefore has no projection on the divergence-free critical modes.
The bifurcation is therefore a pitchfork, and there is no quadratic (hexagonal) resonance, including for the combinations
$\bq_j\pm\bq_k$ that lie on the unit circle. Transport enters at second order only through slaved longitudinal
harmonics at $\bq_j\pm\bq_k$ and $2\bq_j$, with amplitudes $\propto1/(\rho\Sigma)$: the harmonic amplitude is set by how weakly
the longitudinal mode at that wavenumber is damped.

Requiring that the expansion remain bounded at cubic order (the solvability condition) gives
\begin{equation}
\partial_ta_1=\Gamma a_1-\chi_s|a_1|^2a_1-\sum_{j\neq1}\chi(\theta_{1j})|a_j|^2a_1,
\label{eq:ampeq}
\end{equation}
where
\begin{equation}
\begin{gathered}
\chi_s=3\Gamma+\eta_s,\qquad \eta_s=\frac1{4\rho\Sigma(2)},\\
\chi(\theta)=\Gamma\big(2+4\cos^2\theta\big)+\eta(\theta),\\
\eta(\theta)=\frac{2c^2(\cos\theta-\frac12)^2}{\rho\Sigma(2c)}+\frac{2s^2(\cos\theta+\frac12)^2}{\rho\Sigma(2s)},
\end{gathered}
\label{eq:g}
\end{equation}
and where $\theta_{1j}$ is the angle between $\bq_1$ and $\bq_j$, $c=\cos\tfrac\theta2$, $s=\sin\tfrac\theta2$, and
$2c$, $2s$ are the lengths of $\bq_1\pm\bq_j$. The parts $3\Gamma$ and $\Gamma(2+4\cos^2\theta)$ come from the cubic
saturation. The transport parts $\eta_s$ and $\eta(\theta)$ do not depend on $\Gamma$ and are non-negative. The term $\eta_s$
comes from the $2\bq_1$ harmonic beating with $a_1^*$; its advective part vanishes because $\he_1\cdot\bq_1=0$, so
it comes from the rotation term alone. The term $\eta(\theta)$ comes from the $\bq_1\pm\bq_j$ harmonics. As checks,
$\eta(\theta)=\eta(\pi-\theta)$ and $\eta(0)=2\eta_s$, so $\chi(0)=2\chi_s$ exactly, and
$\eta(\pi/2)=1/[2\rho\Sigma(\sqrt2)]$. The coefficients are real and symmetric, so Eq.~\eqref{eq:ampeq} is a gradient flow at
this order, although the full dynamics is not variational. Drifting or oscillating states are therefore not described at this order.

\subsection{Stripes versus squares}\label{sec:selection}
The immediate question is whether stripes or square vortex lattices are selected. 
Stripes have $|a|^2=\Gamma/\chi_s$, and a mode at angle $\theta$ decays on the stripe if and only if $\chi(\theta)>\chi_s$, i.e.,
$\eta(\theta)-\eta_s>\Gamma(1-4\cos^2\theta)$. The right side is positive only for $\pi/3<\theta<2\pi/3$. At
$\theta=\pi/2$ the condition is
\begin{equation}
\Gamma<\Gamma_c\equiv\eta(\pi/2)-\eta_s=\frac1{2\rho\Sigma(\sqrt2)}-\frac1{4\rho\Sigma(2)}.
\label{eq:threshold}
\end{equation}
Since $\chi(\pi/2)-\chi_s=\eta(\pi/2)-\eta_s-\Gamma$, the cubic saturation favors squares by $\Gamma$ and transport
favors stripes by $\eta(\pi/2)-\eta_s$; stripes are selected when the transport contribution is larger.

\begin{figure*}
\centering
\input{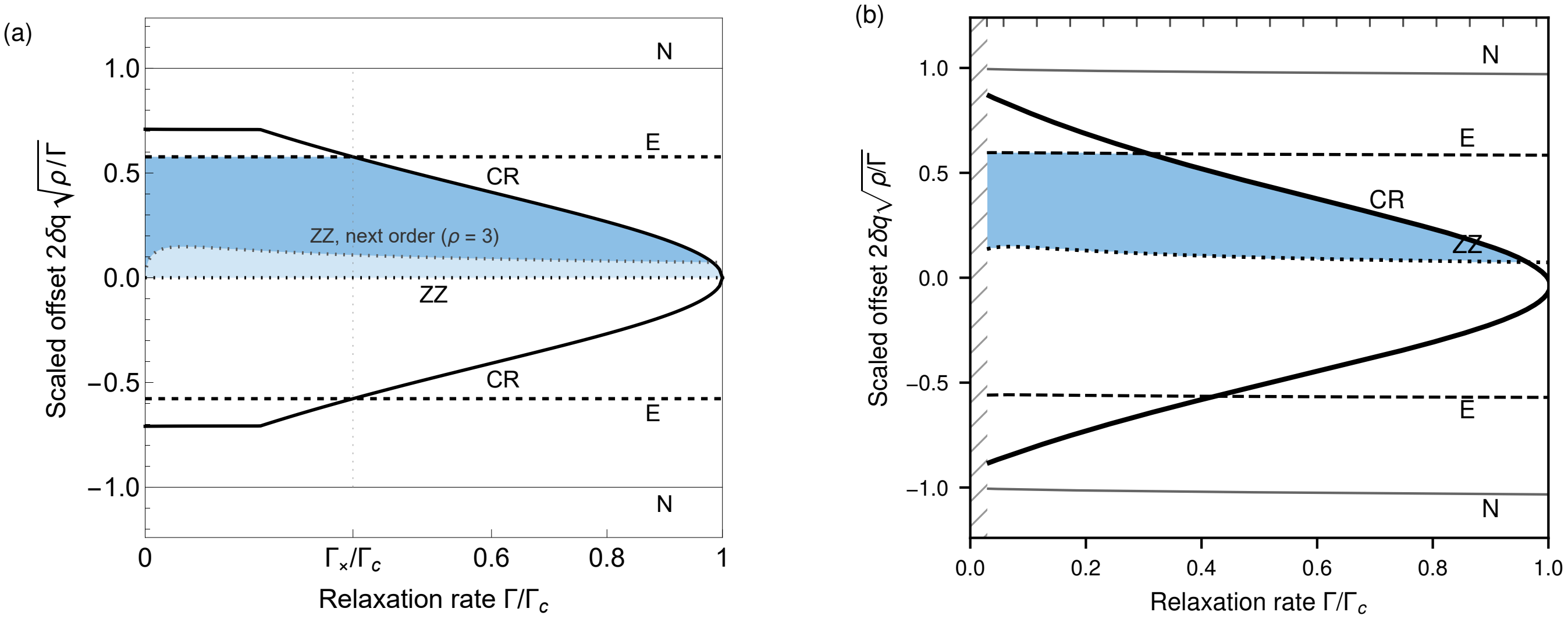}%
\figBalloonRow{0.33\textwidth}
\caption{Busse balloon of stripes near onset for the lowest-order model at $\kappa=0$, $\lambda=0.5$, in the plane of the relaxation
rate $\Gamma/\Gamma_c$ and the scaled wavenumber offset $K=2\delta q\,(\rho/\Gamma)^{1/2}$ from the critical circle.
Both panels end at $\Gamma=\Gamma_c$ [Eq.~\eqref{eq:threshold}], above which squares are selected (Fig.~\ref{fig:wnl}).
Shaded: stable stripes; in (a), light shading marks stripes that are stable at Newell--Whitehead--Segel order but
zigzag unstable at the next order for $\rho=3$. Curves: Eckhaus (E, dashed), zigzag (ZZ), cross-roll (CR, solid), and neutral stability (N). In (a) the CR curve is the edge of stability to all modes on the critical circle (Sec.~\ref{sec:modulated}); in (b) it is the edge for transverse Bloch wavenumbers $\beta\ge0.5$.
(a)~Newell--Whitehead--Segel order (Sec.~\ref{sec:modulated}). The Eckhaus and cross-roll curves are drawn at both
signs of $K$ over the whole range of $\Gamma$; they cross at $\Gamma_\times$. Gray dotted curve: zigzag boundary at the
next order [Eq.~\eqref{eq:zigzag}] for $\rho=3$, the value of panel (b). (b)~Numerical: linear stability of
steady stripes of Eq.~\eqref{eq:eom} on the unbounded plane at $\rho=3$ to perturbations of all wavevectors (Floquet--Bloch analysis; SM, Sec.~\ref{sec:numerics}); zigzag
dotted, both edges of the cross-roll-stable band shown, neutral stability in gray. Hatched: no data for
$\Gamma/\Gamma_c<0.03$.
}
\label{fig:balloon}
\end{figure*}
Without transport ($\eta\equiv0$) the condition fails for every $\Gamma>0$ and squares are selected:
$\chi(\pi/2)/\chi_s=2/3$ regardless of the parameters, because the critical eigenvectors are locked to their
wavevectors. The same holds in the incompressible Swift--Hohenberg-type models of microswimmer suspensions, which form
square vortex lattices and no stationary stripes; there, weakly nonlinear analysis confirms the square lattice, and
stripes appear only when an external field orients the swimmers~\cite{Reinken2019,Reinken2022,Reinken2024}.

For the lowest-order symbols, $\Sigma(\sqrt2)=1+4\kappa+4\lambda$ and
$\Sigma(2)=1+8\kappa+16\lambda$, so $\Gamma_c>0$, and $\rho\Gamma_c=5/36\simeq0.139$ at $\kappa=0$, $\lambda=0.5$. The interaction enters stripe selection only
through the longitudinal damping at $\sqrt2\,q_*$ and $2q_*$: in dimensional times, stripes are selected if and only if
$T_a^2/T_g<T_0\big\{1/[2\Sigma(\sqrt2)]-1/[4\Sigma(2)]\big\}$.

Equation~\eqref{eq:threshold} holds for any longitudinal symbol $\Sigma$. For the lowest-order $\Sigma$ of
Eq.~\eqref{eq:LambdaSigma} with $\kappa,\lambda\ge0$, the $\pi/2$ mode is the most dangerous one: a selection lemma
(SM, Sec.~\ref{sec:lemma}) proves that $\chi(\theta)$ lies
on or above the chord $(1-\cos^2\theta)\chi(\pi/2)+\cos^2\theta\,\chi(0)$, with $\chi(0)=2\chi_s$. Hence
$\chi(\theta)>\chi_s$ for all $\theta$ whenever $\chi(\pi/2)>\chi_s$, and $\Gamma_c$ of Eq.~\eqref{eq:threshold} is the
threshold for stripes. Squares have $|a|^2=\Gamma/[\chi_s+\chi(\pi/2)]=\Gamma/[5\Gamma+\eta_s+\eta(\pi/2)]$. Two-mode stability requires
$\chi(\pi/2)<\chi_s$, i.e., $\Gamma>\Gamma_c$. A third mode at angle $\theta$ decays if and only if
$3\Gamma+\eta(\theta)+\eta(\pi/2-\theta)-\eta_s-\eta(\pi/2)>0$, which the lemma also proves. Stripes and squares therefore exchange stability at $\Gamma=\Gamma_c$
[Fig.~\ref{fig:wnl}(a); stable numerical squares above and stripes below $\Gamma_c$ in Fig.~\ref{fig:wnl}(b),(c)].

Below $\Gamma_c$, the selected stripes are, to leading order,
\begin{equation}
\bP=2a\hy\cos x+\frac{a^2}{\rho\Sigma(2)}\hx\sin2x .
\end{equation}
The leading part is divergence-free; the harmonic is longitudinal and carries no velocity. The peak stripe
speed is $2|a|$ in units of $wP_s$.

\subsection{Modulated stripes}\label{sec:modulated}
Above onset, stripes exist over a range of wavenumbers, but only a band of them is stable. This subsection determines that band, the stability (Busse) balloon of Fig.~\ref{fig:balloon}: analytically near onset, from an envelope equation [Fig.~\ref{fig:balloon}(a)], and numerically from the full equation~\eqref{eq:eom} [Fig.~\ref{fig:balloon}(b)]. The band is bounded by three instabilities, which we treat in turn: the Eckhaus instability, a modulation along the stripe wavevector; the zigzag instability, an undulation of the stripes; and the cross-roll instability, the growth of stripes at right angles to the original ones. The last two have counterparts in enamel, which we describe at the end of the corresponding parts.

For a stripe with slowly modulated envelope $a(x,y,t)$ and wavevector along $\hx$, the critical manifold is
parameterized by a stream function, which keeps $\bP_1$ exactly solenoidal (SM, Sec.~\ref{sec:nws}). At leading order in the modulation, which we call
Newell--Whitehead--Segel order~\cite{CrossHohenberg1993}, the envelope equation is
\begin{equation}
\partial_ta=\Gamma a+4\rho\Big(\partial_x-\frac i2\partial_y^2\Big)^2a-\chi_s|a|^2a,
\label{eq:NWS}
\end{equation}
with $\partial_x\sim(\Gamma/\rho)^{1/2}$, $\partial_y\sim(\Gamma/\rho)^{1/4}$, $\partial_t\sim\Gamma$. It is the real Ginzburg--Landau
form, and the non-variational transport enters only through $\chi_s$. 

\subsubsection{Stable band and Eckhaus instability}
The stripes $a=|a|e^{i\,\delta q\,x}$, $|a|^2=[\Gamma-4\rho(\delta q)^2]/\chi_s$, have wavenumber
$1+\delta q$. Rescaled, Eq.~\eqref{eq:NWS} is the standard Newell--Whitehead--Segel equation,
so the stability of its stripes is known~\cite{CrossHohenberg1993,Hoyle2006}. With the scaled offset
$K=2\delta q\,(\rho/\Gamma)^{1/2}$, stripes exist for $K^2<1$ and are stable to all modulations (longitudinal,
transverse, and oblique) if and only if $0\le K\le1/\sqrt3$, i.e.,
\begin{equation}
0\le\delta q\le\Big(\frac{\Gamma}{12\rho}\Big)^{1/2}.
\label{eq:band}
\end{equation}
The upper edge is the Eckhaus boundary; the lower edge is the zigzag boundary.

\subsubsection{Zigzag instability}
At Newell--Whitehead--Segel order the transverse phase-diffusion coefficient is $D_\perp=4\rho\,\delta q$, so the zigzag boundary lies on the critical circle. The transport moves it at the next order. A
calculation with the stripe and its two transverse sidebands (SM, Sec.~\ref{sec:zigzag}) gives
\begin{equation}
D_\perp=4\rho\,\delta q-\frac{|a|^2}{2\rho}\Big[1+\frac{2(\kappa+4\lambda)}{\Sigma(2)^2}\Big],
\label{eq:zigzag}
\end{equation}
so the zigzag boundary is at $\delta q_{\rm zz}=[|a|^2/(8\rho^2)]\,[1+2(\kappa+4\lambda)/\Sigma(2)^2]>0$. The cubic saturation
does not contribute. Most of the shift comes from the slaved transverse harmonic near zero wavenumber, a mean shear flow along the stripe wavevector, so it
depends only weakly on $\kappa$ and $\lambda$. In the scaled offset the shift is of relative order
$(\Gamma/\rho)^{1/2}$, but its coefficient can be large: at fixed
$\rho$ it is largest at $\Gamma=\eta_s/3$, where $K_{\rm zz}\simeq[\Sigma(2)/48]^{1/2}[1+2(\kappa+4\lambda)/\Sigma(2)^2]/\rho$, about 0.15 at $\rho=3$ for $\kappa=0$, $\lambda=0.5$.
On the unbounded plane, stripes at the critical wavenumber are therefore zigzag unstable, and the stable band lies at
slightly larger wavenumbers. Equation~\eqref{eq:zigzag} reproduces the numerical zigzag boundary to within 0.25\%
[Fig.~\ref{fig:balloon}(b)]. The zigzag instability is a long-wavelength instability: a transverse
modulation of wavenumber $\beta$ grows at the rate $-D_\perp\beta^2$ for small $\beta$, and the linear damping
stabilizes larger $\beta$~\cite{CrossHohenberg1993,Hoyle2006}. A box that is periodic across the stripe wavevector
with period $L_y$ admits only multiples of $2\pi/L_y$, so stripes with $D_\perp<0$ are linearly stable in a box too
narrow to hold an unstable $\beta$. This is consistent with the linear stability of the numerical stripes computed in a box of side
$10\pi$ [Fig.~\ref{fig:wnl}(c)].

\begin{figure}
\centering
\includegraphics{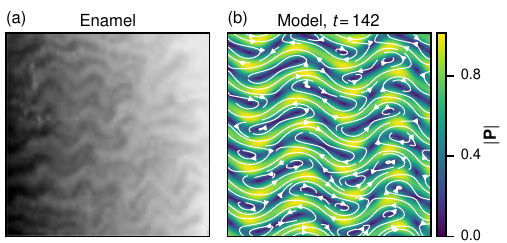}
\caption{Zigzag Hunter--Schreger bands in enamel compared with zigzag stripes of the model. (a)~Tooth crown from the
hyaenid and canid sample of Ref.~\cite{Tseng2012} (stereomicroscope, $30\times$; taxon and scale not given there). From
Ref.~\cite{Tseng2012}, Fig.~3B (CC BY 4.0). (b)~Numerical solution of Eq.~\eqref{eq:eom} for the lowest-order model at
$\kappa=0$, $\lambda=0.5$, $\Gamma=0.1$, $\rho=0.5$, started from steady straight stripes with scaled offset $K=-0.50$ plus
small noise, at $t=142$ (units of $T_a$), late in the zigzag stage; later the zigzags break up (see text). Shown is a central
square of half the box side, transposed ($x\leftrightarrow y$) so that the bands run across the panel as in (a). Color:
$|\bP|$; white lines: streamlines of $\bv$. The comparison is qualitative.
}
\label{fig:zigzag}
\end{figure}

In a box wide enough to hold an unstable $\beta$, straight stripes on the zigzag-unstable side of the band develop a
transverse undulation (Fig.~\ref{fig:zigzag}). Close to onset the undulation stays shallow. Its tilt grows with the wavenumber offset
$|\delta q|=|K|(\Gamma/\rho)^{1/2}/2$, which the stripe selection and Eckhaus conditions allow to be large only when
$\Gamma/\rho$ is not small. In a run started from steady straight stripes at $K=-0.50$ plus small noise, in a doubly
periodic box of size $16\pi/(1+\delta q)\times16\pi$ (SM, Sec.~\ref{sec:numerics}), the stripes fold into sharp
zigzags with a period of about two stripe wavelengths [Fig.~\ref{fig:zigzag}(b)]. The parameters of this run are $\Gamma=0.1$ and $\rho=0.5$ ($\Gamma/\Gamma_c=0.36$,
$\Gamma/\rho=0.2$), inside the Eckhaus and cross-roll edges of Fig.~\ref{fig:balloon}(a). The zigzags then pass through a transient lattice of the sideband modes and break up into domains of oblique stripes with defects, which are still unsteady at the end of the run. In enamel, bands folded into
zigzags are the characteristic HSB pattern of bone-cracking carnivores such as
hyaenids~\cite{Ferretti2007,Tseng2012} [Fig.~\ref{fig:zigzag}(a)]. 
\begin{figure*}
\centering
\includegraphics[width=\textwidth]{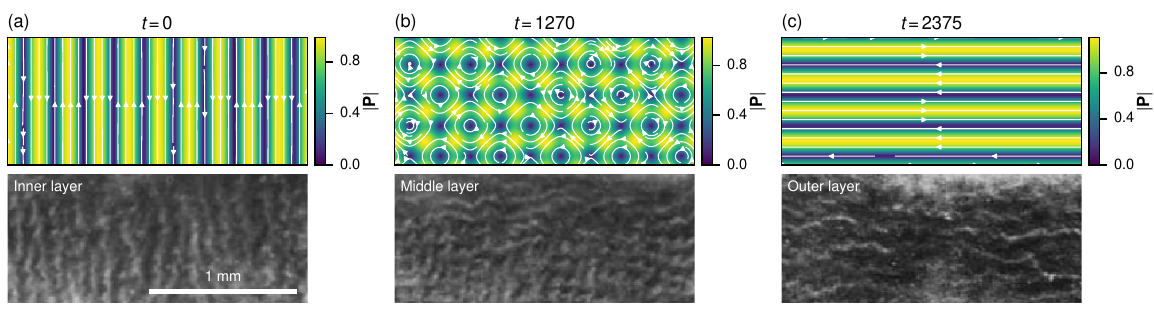}
\caption{Simulated cross-roll reorientation (top row) compared with the compound Hunter--Schreger band (HSB)
configuration (bottom row), in three columns (a)--(c) that run from early to late. Top: lowest-order model at
$\kappa=0$, $\lambda=0.5$, $\Gamma=0.037$, $\rho=3$
($\Gamma_\times<\Gamma<\Gamma_c$, $\Gamma/\Gamma_c=0.80$, $\rho\Gamma=0.111$), started from steady straight stripes with scaled offset
$K=2\delta q\,(\rho/\Gamma)^{1/2}=0.46$ from the critical circle [between the cross-roll edge 0.27 and the Eckhaus
edge 0.58 of Fig.~\ref{fig:balloon}(a)] plus small noise, at (a)~$t=0$, (b)~$t=1270$, during the reorientation, and
(c)~$t=2375$, the state to which the pattern relaxes after the cross-roll
(units of $T_a$; SM, Sec.~\ref{sec:numerics}). The box is doubly periodic, of size
$10\pi/(1+\delta q)\times10\pi$; shown is a central window of full width in $x$ and height $L_x/2.35$ in $y$, the
aspect ratio of the sections below. Color: $|\bP|$ (scale per panel); white lines: streamlines of $\bv$. Bottom: tangential section of the protoconid of a lower molar of
\textit{Hyrachyus minimus} (KOE 4050; middle Eocene, Geiseltal, Germany) at three sequential levels: (a)~inner layer
(transverse HSBs), (b)~middle level (transitional orientation), (c)~outer layer (vertical HSBs); the inner layer forms
first. Modified from Ref.~\cite{Koenigswald2011}, Fig.~8 (CC BY 4.0): central half of a strip cropped from the interior of each panel, rotated by
$90^\circ$, labels and scale bar redrawn. Movie~2 (SM) shows the whole run in the whole box.
}
\label{fig:crossroll}
\end{figure*}

\subsubsection{Cross-roll instability}
Off the critical circle, the only change is the smaller stripe amplitude $|a|^2=[\Gamma-4\rho(\delta q)^2]/\chi_s$. A
perpendicular mode $b$ on the critical circle obeys $\partial_tb=[\Gamma-\chi(\pi/2)|a|^2]\,b$, so it decays if and only if
$\chi(\pi/2)|a|^2>\Gamma$. With $\chi(\pi/2)-\chi_s=\Gamma_c-\Gamma$, this is
\begin{equation}
(\delta q)^2<\frac{\Gamma}{4\rho}\,\frac{\Gamma_c-\Gamma}{2\Gamma+\eta(\pi/2)},
\end{equation}
which reduces to $\Gamma<\Gamma_c$ at $\delta q=0$. The lemma (SM, Sec.~\ref{sec:lemma}) gives $\chi(\theta)\ge\min\{\chi(\pi/2),2\chi_s\}$. The $2\chi_s$ branch (modes near $\theta=0$) requires only
$4\rho(\delta q)^2<\Gamma/2$, which lies outside the Eckhaus band, so $\theta=\pi/2$ is the binding cross-roll
direction. The cross-roll edge meets the Eckhaus edge $(\delta q)^2=\Gamma/(12\rho)$ at
\begin{equation}
\Gamma_\times=\frac{2\eta(\pi/2)-3\eta_s}{5},
\end{equation}
which is positive since $4\Sigma(2)>3\Sigma(\sqrt2)$ ($\rho\Gamma_\times=0.050$ and $\Gamma_\times/\Gamma_c=0.36$
at $\kappa=0$, $\lambda=0.5$). For $\Gamma<\Gamma_\times$ the Eckhaus edge bounds the stable band from above; for
$\Gamma_\times<\Gamma<\Gamma_c$ the cross-roll edge does, and stripes with offsets between the two edges are unstable
to cross-rolls only [Fig.~\ref{fig:balloon}(a)]. At Newell--Whitehead--Segel order, transport thus affects the stable band only through the cross-roll instability,
which also decides whether stripes are selected at all; at the next order it also moves the zigzag boundary
[Eq.~\eqref{eq:zigzag}].

The terms omitted in Eq.~\eqref{eq:NWS} (next-order
dispersion, cubic terms with derivatives from the saturation and the second-harmonic feedback, and the mean-polarity
feedback) are smaller by a factor $(\Gamma/\rho)^{1/2}$ and shift these edges by $O(\Gamma/\rho)$ in the offset;
the shift of the zigzag boundary is Eq.~\eqref{eq:zigzag}.
Boundaries away from onset require the full equation~\eqref{eq:eom}; we compute them from the numerical stability
of its steady stripes at $\rho=3$ [Fig.~\ref{fig:balloon}(b)].

The cross-roll instability changes the orientation of the stripes without any external cue
(Fig.~\ref{fig:crossroll}). In a numerical solution of Eq.~\eqref{eq:eom} started from straight stripes in the
cross-roll-unstable strip ($\Gamma/\Gamma_c=0.80$, $K=0.46$, between the cross-roll edge $K=0.27$ and the Eckhaus edge $K=0.58$), with small noise, the perpendicular mode grows, the pattern passes through a transitional
lattice in which both orientations are present, and it relaxes to stripes rotated by $90^\circ$. The
parameters do not change during the run. A similar sequence is seen
through the thickness of the enamel of some mammals. In the compound HSB configuration~\cite{Koenigswald2011} the
bands are transverse in the inner enamel, which forms first, and vertical in the outer enamel, with a zone of
transitional orientation between them (Fig.~\ref{fig:crossroll}). In the model, such a rotation is
the exchange of two orientations of the same instability. We show it as an illustration of what the model can
produce, not as an account of how the tissue reaches this state: the initial wavenumber is imposed in this run, and the model does not say how the tissue would arrive at it.

\subsection{Behavior far from onset}\label{sec:far}

\begin{figure*}
\centering
\includegraphics[width=\textwidth]{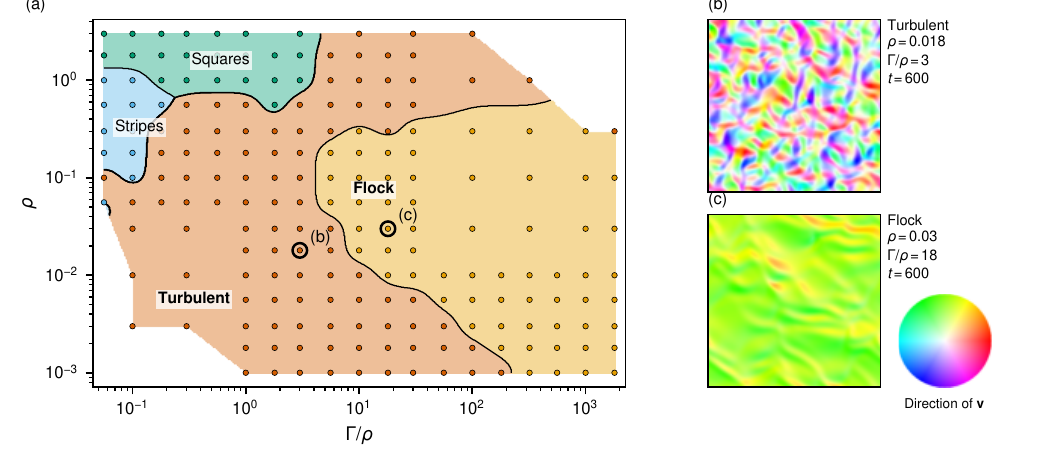}
\caption{Regimes of the model far from onset at $\kappa=0$, $\lambda=0.5$ on a doubly periodic box of
side $20\pi$. (a)~Regimes in $(\Gamma/\rho,\rho)$; dots are the 198 simulations, colored by the class of the end state (steady squares and slowly evolving square patches shown as one class) at the end of its run, $t\ge\max(600,10/\Gamma)$ (one realization each), and regions are interpolated between neighboring
simulations (blank where none are nearby), so the boundaries are not computed transitions. (b)~Turbulent end state ($\rho=0.018$, $\Gamma/\rho=3$)
and (c)~flock ($\rho=0.03$, $\Gamma/\rho=18$), both at $t=600$; color: direction of the flow $\bv$ (wheel), with
saturation $|\bv|$ relative to its 99th percentile in each panel. Times in units of $T_a$. Movie~3 (SM) shows one run
of each regime over $0\le t\le600$.
}
\label{fig:far}
\end{figure*}

Away from onset, we solve Eq.~\eqref{eq:eom} in a doubly periodic square box of side $20\pi$ (ten critical
wavelengths) from order-one random initial conditions, on a grid in $\Gamma/\rho$ and $\rho$ at $\kappa=0$,
$\lambda=0.5$ (Fig.~\ref{fig:far}). Each end state is classified from its polar order $|\langle\bP\rangle|$
relative to the rms polarity, the density of point defects of the direction of $\bP$, the orientational order of
the power spectrum, and the rate at which the spectrum changes in time. The periodic patterns analyzed above, squares
and stripes with defects, are found only at small $\Gamma/\rho$; the squares ($\rho\ge1$) give way to slowly evolving patches of squares ($\rho\ge0.56$) as
$\Gamma/\rho$ increases. Over most of the diagram the end state is in none of these classes, and the flow is typically turbulent: unsteady, without polar order
or a dominant orientation, with defects throughout [Fig.~\ref{fig:far}(b)]. At large $\Gamma/\rho$ and
small $\rho$ the layer instead flocks: the polarity orders globally, defects are rare, and the flow is a nearly
uniform translation carrying weak, elongated modulations [Fig.~\ref{fig:far}(c)]. This behavior is largely consistent
with that of comparable models of polar active matter, namely the Toner--Tu theory of
flocks~\cite{TonerTu1995,Marchetti2013} and the Swift--Hohenberg-type models of dense bacterial
suspensions~\cite{Wensink2012,Dunkel2013,Heidenreich2016,Reinken2018,James2018}.

The flocking regime is unlikely to be biologically relevant: there the ameloblasts are strongly aligned, which defeats the
mechanical purpose of decussation, the interlocking of rods that resists fracture. We therefore presume that the
tissue does not operate at small $\rho$. The turbulent regime, in contrast, also yields interlocking rods and
remains plausible; it may correspond to the gnarled enamel found at the cusps of human teeth, where the rod paths twist irregularly~\cite{Nanci2013}.  

\section{Conclusion}\label{sec:conclusion}

We have formulated a continuum description of the secretory ameloblast layer from three assumptions: self-propulsion
in a confluent layer, a polarity carried by the cells, and an isotropic coupling between the polarities of neighboring
cells. In this model, the coupling destabilizes the polarity $\bP$ at a finite wavenumber, and $\bP$
is coupled to an incompressible active flow $\bv=\Pperp[\bP]$ that transports it corotationally. Fitted to the cell flows
reconstructed from synchrotron tomography of nine carnivore enamel samples, with six parameters per sample, the model
reproduces the direction and large-scale structure of the measured flow. A weakly nonlinear
analysis, in the lowest-order form of the model, shows that the instability of $\bP=0$ is carried by divergence-free modes without a quadratic
resonance, and that the selection between squares and stripes is decided by the competition between the cubic saturation, which favors
squares, and the transport, which favors stripes. Stripes are selected when the relaxation rate $\Gamma$ is below $\Gamma_c$, and their stable band is bounded
by the zigzag, cross-roll, and Eckhaus instabilities. Numerical solutions in the cross-roll-unstable part of this band
reorient straight stripes by $90^\circ$ through a transitional state resembling the compound HSB
configuration (Fig.~\ref{fig:crossroll}). Far from onset, the same model gives turbulent and flocking states
(Fig.~\ref{fig:far}). Taken together, these results support a self-organized flow of an active polar layer as a plausible explanation of the patterning of enamel rods. The model is phenomenological and rests on several simplifying assumptions, and we do not claim that it is the exact description of decussation.

Three directions remain open. First, the model as analyzed here, on a domain without boundaries, is isotropic and has no preferred orientation: in the
numerical solutions shown, the direction of the stripes is set by the initial condition. In the tooth the
pattern forms behind a moving secretory front, and the role of this front in selecting and aligning the
orientation of the bands remains to be examined. Second, the comparison with data covers nine samples from four animals. Three measurements would sharpen it: the daily growth lines along the rods, which convert depth to time; reconstructions that reach the EDJ, which record the onset of the pattern; and longitudinal sections, which give the net drift of the cells. A quantitatively representative model would likely also require a large dataset from a single species and a more systematic inference scheme, such as
the data-driven identification of governing equations~\cite{Brunton2016,Supekar2023}. Third, the correspondence suggested in Sec.~\ref{sec:far} between the gnarled enamel of the cusps and the turbulent states found far from onset remains to be tested against data.

More broadly, enamel preserves the path of every cell of a tissue over months to years, and so offers a record of collective cell motion on time scales that live imaging does not reach.

\begin{acknowledgments}
We thank Dwayne Arola for making the synchrotron tomography data available and Debbie Guatelli-Steinberg for helpful
discussions.
\end{acknowledgments}

\section*{AI Use Disclosure}
Claude Code (Anthropic; Claude models up to Claude Fable~5.2) was used to write and run the simulation, data-analysis,
and figure code, to check the analytical results symbolically and numerically, and to draft and edit the text. The
authors directed this work, reviewed and verified its output, and take full responsibility for the content of the
paper.

\nocite{Courtier1994,Gratton2007,Paige1982,Grossmann2014}
\bibliography{refs}

\clearpage
\onecolumngrid
\setcounter{equation}{0}
\setcounter{figure}{0}
\setcounter{table}{0}
\setcounter{section}{0}
\renewcommand{\theequation}{S\arabic{equation}}
\renewcommand{\thesection}{S\arabic{section}}
\renewcommand{\thetable}{S\arabic{table}}
\renewcommand{\thefigure}{S\arabic{figure}}
\renewcommand{\theHequation}{S\arabic{equation}}
\renewcommand{\theHsection}{S\arabic{section}}
\renewcommand{\theHtable}{S\arabic{table}}
\renewcommand{\theHfigure}{S\arabic{figure}}

\begin{center}
{\large\bfseries Supplemental Material:\\ Self-organized cell flows recorded in the microstructure of tooth enamel\par}
\end{center}
\vspace{1em}

Section~\ref{sec:kernel} supports the model of Sec.~\ref{sec:model} of the main text,
Secs.~\ref{sec:harmonics}--\ref{sec:zigzag} the weakly nonlinear analysis of Sec.~\ref{sec:wnl}, Sec.~\ref{sec:numerics} the
numerical solutions, and Secs.~\ref{sec:dataprep} and \ref{sec:pdefit} the data analysis of Sec.~\ref{sec:data}. Equation,
figure, and table numbers without the prefix S refer to the main text.

\section{Microscopic realization and pair kernel}\label{sec:kernel}
This section gives a model of interacting cells whose noise-free mean-field limit is Eq.~\eqref{eq:eom-phys}.
It belongs to the family of self-propelled particle models with short-range alignment and longer-range
antialignment introduced in Ref.~\cite{Grossmann2014}.

\paragraph{Rules.} Cell $i$ has in-plane position $\bx_i$ and polarity $\mathbf p_i$, whose magnitude is a dynamical
variable. The polarities are coupled in pairs by a kernel $\bJ(\br)$ with two radial functions,
\begin{equation}
\bJ(\br)=J_s(r)\,\boldsymbol\delta+J_t(r)\big(2\hat{\br}\hat{\br}-\boldsymbol\delta\big),
\label{eq:Jkernel}
\end{equation}
both assumed integrable. This is the most general isotropic, mirror-symmetric bilinear coupling between two planar
vectors: $\boldsymbol\delta$ and the traceless $2\hat\br\hat\br-\boldsymbol\delta$ span the symmetric tensors built from
$\hat\br$. For $\mathbf p_i=p_i(\cos\theta_i,\sin\theta_i)$ and $\hat\br=(\cos\varphi,\sin\varphi)$,
\begin{equation}
\mathbf p_1\cdot\bJ\cdot\mathbf p_2=p_1p_2\big[J_s\cos(\theta_1-\theta_2)+J_t\cos(\theta_1+\theta_2-2\varphi)\big].
\end{equation}
The function $J_s$ couples orientations irrespective of the bond direction ($J_s>0$ aligns). The function $J_t$ couples
the orientations to the bond direction [$J_t>0$ favors head-to-tail alignment and side-by-side antialignment;
Fig.~\ref{fig:model}(a)]. With the single-cell potential
$V(\mathbf p)=\tfrac{V_2}{2}|\mathbf p|^2+\tfrac{V_4}{4}|\mathbf p|^4$, $V_4>0$, the energy is
$E=\sum_iV(\mathbf p_i)-\frac12\sum_{i\neq j}\mathbf p_i\cdot\bJ(\bx_i-\bx_j)\cdot\mathbf p_j$, and
\begin{equation}
\dot\bx_i=w\,\mathbf p_i-\nabla\Pi(\bx_i),\qquad
\dot{\mathbf p}_i=-G\frac{\partial E}{\partial\mathbf p_i}+\tfrac12\,\omega(\bx_i)\,\hz\times\mathbf p_i .
\label{eq:rules}
\end{equation}
The cells self-propel along their polarity and the confluence pressure $\Pi$ holds the density at $n_0$; the polarity
descends the energy with mobility $G$ and rotates at the rotation rate $\omega/2$ of the cell flow. $\Pi$ and
$\omega=\nabla\times\bv$ are fields of the collective flow $\bv$, the mean cell velocity. The energy acts on the
polarities only: there is no force $-\partial E/\partial\bx_i$ on the positions.

\paragraph{Mean-field limit.} In the mean-field limit each cell feels the field
$\int\bJ(\bx-\bx')\cdot\bM(\bx')\,d^2x'$ of the moment density $\bM$, and $\Pi$ keeps the mean velocity
divergence-free. Without noise, the state in which all cells at $\bx$ have the same polarity $\bP(\bx,t)$ is an exact
solution: $\dot\bx$ and $\dot{\mathbf p}$ depend on position only through fields, so cells at the same point with the
same polarity stay together. Then $\bM=n_0\bP$, $\bv=w\Pperp[\bP]$, and
\begin{equation}
\partial_t\bP+(\bv\cdot\nabla)\bP-\tfrac12\,\omega\,\hz\times\bP=-G\Big[V_2\bP+V_4|\bP|^2\bP-n_0\,\bJ*\bP\Big],
\label{eq:eom-kernel}
\end{equation}
where $*$ is convolution. With the symbols
$\hat J_\perp$, $\hat J_\parallel$ of the kernel on transverse and longitudinal fields (below), $\hat J_\perp$
maximal at $q_*$, and $U=\hat J_\perp(q_*)-\hat J_\perp(0)>0$, this is Eq.~\eqref{eq:eom-phys} with
\begin{equation}
\begin{gathered}
T_0=\frac1{Gn_0U},\qquad T_g=\frac1{G[n_0\hat J_\perp(q_*)-V_2]},\qquad
P_s=\Big[\frac{n_0\hat J_\perp(q_*)-V_2}{V_4}\Big]^{1/2},\\
\Lambda\Big(\frac q{q_*}\Big)=\frac{\hat J_\perp(q_*)-\hat J_\perp(q)}U,\qquad
\Sigma\Big(\frac q{q_*}\Big)=\frac{\hat J_\perp(q_*)-\hat J_\parallel(q)}U .
\end{gathered}
\label{eq:identification}
\end{equation}
The product $\rho\Gamma=T_a^2/(T_gT_0)=G^2n_0UV_4/(q_*w)^2$ does not depend on $V_2$, so at fixed kernel and activity
the approach to threshold ($V_2\to n_0\hat J_\perp(q_*)$) is a curve of constant $\rho\Gamma$.

\paragraph{Symbols.} Let $\hat\bJ(\bq)=\int d^2r\,\bJ(\br)e^{-i\bq\cdot\br}$ and set $\bq=q\hx$. With
$\hat\br=(\cos\varphi,\sin\varphi)$, $2\hat\br\hat\br-\boldsymbol\delta=\begin{pmatrix}\cos2\varphi&\sin2\varphi\\
\sin2\varphi&-\cos2\varphi\end{pmatrix}$, and
\begin{equation}
\int_0^{2\pi}d\varphi\,e^{-iqr\cos\varphi}=2\pi\mathrm J_0(qr),\qquad
\int_0^{2\pi}d\varphi\,e^{-iqr\cos\varphi}\cos2\varphi=-2\pi\mathrm J_2(qr),\qquad
\int_0^{2\pi}d\varphi\,e^{-iqr\cos\varphi}\sin2\varphi=0 ,
\end{equation}
where $\mathrm J_n$ is the Bessel function of the first kind of order $n$. Hence $\hat\bJ(\bq)=\hat J_s(q)\boldsymbol\delta-\hat J_t(q)(2\hq\hq-\boldsymbol\delta)$ with the Hankel transforms
\begin{equation}
\hat J_s(q)=2\pi\int_0^\infty r\,J_s(r)\,\mathrm J_0(qr)\,dr,\qquad
\hat J_t(q)=2\pi\int_0^\infty r\,J_t(r)\,\mathrm J_2(qr)\,dr .
\label{eq:Jsymbols}
\end{equation}
The convolution is diagonal in the longitudinal ($\hq$) and
transverse ($\hz\times\hq$) basis, with $\hat J_\parallel=\hat J_s-\hat J_t$ and $\hat J_\perp=\hat J_s+\hat J_t$.
Because $\mathrm J_2(0)=0$, the two channels coincide at $q=0$, and a positive $\hat J_t$ raises the transverse channel
above the longitudinal one at finite $q$. The first instability of $\bP=0$ is in the transverse channel if
$\hat J_\perp$ has its maximum at a finite wavenumber $q_*$ and $\hat J_\parallel$ lies below that maximum at all $q$;
the threshold is $V_2=n_0\hat J_\perp(q_*)$.

\paragraph{Long-wave moments.} With $\mathrm J_0(x)=1-\tfrac{x^2}4+\tfrac{x^4}{64}-\cdots$,
$\mathrm J_2(x)=\tfrac{x^2}8-\tfrac{x^4}{96}+\cdots$, and $M^{s,t}_n=\int_0^\infty r^{n+1}J_{s,t}\,dr$,
\begin{equation}
\hat J_{\parallel,\perp}(q)=2\pi M^s_0-\zeta_{\parallel,\perp}q^2+\frac\pi{96}\big(3M^s_4\pm2M^t_4\big)q^4+O(q^6),\qquad
\zeta_{\parallel,\perp}=\frac\pi4\big(2M^s_2\pm M^t_2\big).
\end{equation}
A long-wave transverse instability requires $\zeta_\perp<0$, i.e., $M^t_2>2M^s_2$. The ratio of the $q^2$ coefficients of
$\Sigma$ and $\Lambda$ is $\zeta_\parallel/\zeta_\perp$ for the kernel and $-\kappa$ for the lowest-order
model~\eqref{eq:LambdaSigma}, so $\kappa$ corresponds to $(M^t_2+2M^s_2)/(M^t_2-2M^s_2)$, and $\kappa\ge0$ to
$M^s_2\ge-M^t_2/2$. A long-wave expansion of the kernel, truncated at order $q^4$, does not in general give a bounded
symbol. An isotropic curvature term $\propto|\nabla^2\bP|^2$ in the energy bounds it: it adds the same $q^4$ coefficient to
$\Sigma$ and $\Lambda$ and leaves their difference, $-(\pi/24)M^t_4q_*^4/U$, unchanged. In the lowest-order
model~\eqref{eq:LambdaSigma} this difference is $\lambda-1$, so $\lambda<1$ if and only if $M^t_4>0$, as for a
head-to-tail coupling $J_t>0$.

\section{Multiple-scales expansion and second-order harmonics}\label{sec:harmonics}
This section sets up the expansion near onset and computes the harmonics that the transport slaves to the critical modes.

\paragraph{Ordering.} Write Eq.~\eqref{eq:eom} as $\partial_t\bP=\Gamma(1-|\bP|^2)\bP-\rho\mathcal L\bP-\mathbf N[\bP]$
with $\mathbf N[\bP]=(\bv\cdot\nabla)\bP-\tfrac12\curlP(\hz\times\bP)$, $\bv=\Pperp[\bP]$ (the curl of
$\bv=\Pperp[\bP]$ equals that of $\bP$). The expansion parameter is $\epsilon^2\equiv\Gamma/\rho\ll1$ at fixed $\rho\Gamma$, so
$\Gamma$ and $1/\rho$ are both $O(\epsilon)$ and $\partial_t=O(\Gamma)$. Dividing by $\rho$,
\begin{equation}
\rho^{-1}\partial_t\bP=\epsilon^2(1-|\bP|^2)\bP-\mathcal L\bP-\rho^{-1}\mathbf N[\bP].
\end{equation}
Expand $\bP=\bP_1+\bP_2+\bP_3+\cdots$ with $\bP_n=O(\epsilon^{n-1})$:
\begin{equation}
O(1):\ \mathcal L\bP_1=0,\qquad O(\epsilon):\ \rho\mathcal L\bP_2=-\mathbf N_2,\qquad
O(\epsilon^2):\ \rho\mathcal L\bP_3=-\partial_t\bP_1+\Gamma(1-|\bP_1|^2)\bP_1-\mathbf N_3,
\end{equation}
with $\mathbf N_2=\mathbf N[\bP_1]$ and $\mathbf N_3$ the part of $\mathbf N$ bilinear in $\bP_1,\bP_2$. In these units the
leading field is $O(1)$; the smallness is in the slaved harmonics. The kernel of $\mathcal L$ is
$\bP_1=\sum_ja_j\he_jE_j+\cc$, $E_j=e^{i\bq_j\cdot\bx}$, $|\bq_j|=1$, $\he_j=\hz\times\bq_j$. Each mode is
divergence-free, so $\bv_1=\bP_1$, and $\nabla\times(a_j\he_jE_j)=ia_jE_j$, $\hz\times\he_j=-\bq_j$.

\paragraph{Quadratic forcing.} With the planar identity
$(\bP\cdot\nabla)\bP=\tfrac12\nabla|\bP|^2+\curlP(\hz\times\bP)$, where $\nabla\times\bP=\partial_xP_y-\partial_yP_x$ is the
scalar curl, corotation removes half of the rotation term:
\begin{equation}
\mathbf N_2=\tfrac12\nabla|\bP_1|^2+\tfrac12\curlP[\bP_1](\hz\times\bP_1).
\label{eq:N2}
\end{equation}
The first term is a gradient. The second has component $\mp\tfrac i2a_ja_k^{(*)}(\bq_j\pm\bq_k)$ at $\bq_j\pm\bq_k$ [here and below, $a_k^{(*)}$ denotes $a_k$ for the upper sign and $a_k^*$ for the lower],
parallel to its wavevector. Hence $\Pperp[\mathbf N_2]=0$, the projection on $\ker\mathcal L$ vanishes, the $O(\epsilon)$
problem is solvable without a condition, and no quadratic term enters the amplitude equations. This holds for every
combination $\bq_j\pm\bq_k$, including those on the unit circle ($\theta=\pi/3,2\pi/3$).

\paragraph{Mode-pair geometry.} Set $\hk_+$ along $\hx$, with $s=\sin\tfrac\theta2$, $c=\cos\tfrac\theta2$:
\begin{equation}
\begin{gathered}
\bq_1=(c,-s),\quad\bq_2=(c,s),\quad \he_1=(s,c),\quad\he_2=(-s,c),\quad \hk_+=(1,0),\quad\hk_-=(0,-1),\\
|\bk_+|=2c,\quad|\bk_-|=2s,\quad \he_1\cdot\he_2=\cos\theta,\quad \he_2\cdot\bk_\pm=-\sin\theta,\quad \hk_+\cdot\he_1=s,\quad\hk_-\cdot\he_1=-c .
\end{gathered}
\end{equation}
The gradient part $\tfrac12\nabla|\bP_1|^2$ of Eq.~\eqref{eq:N2} contributes $i\cos\theta\,a_1a_2^{(*)}\bk_\pm$ at
$\bk_\pm$ and $ia_j^2\bq_j$ at $2\bq_j$. The rotation part contributes $\mp\tfrac i2a_1a_2^{(*)}\bk_\pm$ at $\bk_\pm$,
$-\tfrac i2a_j^2\bq_j$ at $2\bq_j$, and nothing at zero wavenumber. Hence
\begin{equation}
\mathbf N_2\big|_{\bk_\pm}=i(\cos\theta\mp\tfrac12)a_1a_2^{(*)}\bk_\pm,\qquad
\mathbf N_2\big|_{2\bq_j}=\tfrac i2a_j^2\bq_j,\qquad \mathbf N_2\big|_0=0,
\end{equation}
all longitudinal. Inverting $\rho\mathcal L$ with the longitudinal symbol $\rho\Sigma$,
\begin{equation}
\bP_2\big|_{\bk_\pm}=-\frac{i(\cos\theta\mp\tfrac12)}{\rho\Sigma(|\bk_\pm|)}a_1a_2^{(*)}\bk_\pm,\qquad
\bP_2\big|_{2\bq_j}=-\frac{i}{2\rho\Sigma(2)}a_j^2\bq_j .
\label{eq:P2}
\end{equation}
\section{Solvability and amplitude equations}\label{sec:solvability}
This section derives the coefficients of the amplitude equations~\eqref{eq:ampeq} and~\eqref{eq:g}.
At $O(\epsilon^2)$, $\rho\mathcal L\bP_3=-\partial_t\bP_1+\Gamma(1-|\bP_1|^2)\bP_1-\mathbf N_3$. Since $\bP_2$ is
longitudinal, its projected velocity and its curl vanish, and only $\bP_1$ transports it:
\begin{equation}
\mathbf N_3=(\bP_1\cdot\nabla)\bP_2-\tfrac12\curlP[\bP_1](\hz\times\bP_2).
\end{equation}
Below, $\mathbb P_1$ is the projection on $\he_1E_1$.

\paragraph{Cubic term.} Self-interaction gives $3\Gamma|a_1|^2a_1$. Each partner $j$ contributes $2\Gamma|a_j|^2a_1$ from
the uniform part of $|\bP_1|^2$ and $2\Gamma\cos^2\theta|a_j|^2a_1$ from each of the $\bq_1\pm\bq_j$ harmonics, in total
$\Gamma(2+4\cos^2\theta_{1j})|a_j|^2a_1$.

\paragraph{Transport, cross terms.} With $\bP_2|_{\bk_\pm}=\mathcal B_\pm\hk_\pm E_\pm$, the $\bk_+$ channel (beating with
$a_2^*\he_2E_2^*$) gives
\begin{equation}
a_2^*\mathcal B_+\big[(\he_2\cdot i\bk_+)(\hk_+\cdot\he_1)+\tfrac i2(\hz\times\hk_+)\cdot\he_1\big]=ia_2^*\mathcal B_+\big[-s\sin\theta+\tfrac c2\big]
=ic(\cos\theta-\tfrac12)a_2^*\mathcal B_+,
\end{equation}
using $\nabla\times(a_2^*\he_2E_2^*)=-ia_2^*E_2^*$ and $\hz\times\hk_+=\hy$. The $\bk_-$ channel (beating with
$a_2\he_2E_2$) gives $is(\cos\theta+\tfrac12)a_2\mathcal B_-$, with $\hz\times\hk_-=\hx$. Substituting $\mathcal B_\pm$ from
Eq.~\eqref{eq:P2},
\begin{equation}
\mathbb P_1[\mathbf N_3]_{\rm cross}=\bigg[\frac{2c^2(\cos\theta-\frac12)^2}{\rho\Sigma(2c)}+\frac{2s^2(\cos\theta+\frac12)^2}{\rho\Sigma(2s)}\bigg]|a_2|^2a_1
=\eta(\theta)|a_2|^2a_1 .
\end{equation}

\paragraph{Transport, self term.} The harmonic at $2\bq_1$ beats with $a_1^*\he_1E_1^*$. Its advective part vanishes
because $\he_1\cdot\bq_1=0$; the rotation part, with $\hz\times\bq_1=\he_1$, gives
$\tfrac i2a_1^*\big(-\tfrac{i}{2\rho\Sigma(2)}a_1^2\big)=\eta_s|a_1|^2a_1$, $\eta_s=1/[4\rho\Sigma(2)]$. This yields
Eqs.~\eqref{eq:ampeq}--\eqref{eq:g}. The amplitude equations are exact at cubic order for mode sets without
nontrivial resonant quartets, which covers stripes, squares, and the three-mode test.

\section{Selection lemma for the lowest-order model}\label{sec:lemma}
This section concerns the lowest-order $\Sigma(q)=1+2\kappa q^2+\lambda q^4$ of Eq.~\eqref{eq:LambdaSigma}, with
$\kappa,\lambda\ge0$. Write $\Sigma_{90}=\Sigma(\sqrt2)=1+4\kappa+4\lambda$, $\Sigma_2=\Sigma(2)=1+8\kappa+16\lambda$, and
$\xi=\cos^2\theta$. With $C=\cos\theta$, $\Sigma(2c)=1+4\kappa(1+C)+4\lambda(1+C)^2$, $\Sigma(2s)$ the same with $-C$,
$c^2=\tfrac12(1+C)$, and $s^2=\tfrac12(1-C)$, the odd powers of $C$ cancel in $\rho\eta(\theta)$, which becomes
\begin{equation}
\rho\,\eta(\theta)=\mathcal T(\xi)=\frac{\Sigma_{90}+4(3\kappa+7\lambda)\xi-16(\kappa+2\lambda)\xi^2}{2\mathcal D(\xi)},\qquad
\mathcal D(\xi)=\Sigma(2c)\Sigma(2s)=\Sigma_{90}^2-8(2\kappa^2+4\kappa\lambda+4\lambda^2-\lambda)\xi+16\lambda^2\xi^2 ,
\label{eq:Tv}
\end{equation}
with $\mathcal T(0)=1/(2\Sigma_{90})=\rho\eta(\pi/2)$ and $\mathcal T(1)=1/(2\Sigma_2)=2\rho\eta_s$.

\paragraph{Lemma.} For all $\kappa,\lambda\ge0$ and $0\le\xi\le1$,
\begin{equation}
\mathcal T(\xi)\ge(1-\xi)\,\mathcal T(0)+\xi\,\mathcal T(1).
\label{eq:chord}
\end{equation}
Since the part $\Gamma(2+4\cos^2\theta)$ from the cubic saturation of $\chi(\theta)$ is linear in $\xi$, this is equivalent to
$\chi(\theta)\ge(1-\xi)\chi(\pi/2)+\xi\chi(0)$, with $\chi(0)=2\chi_s$.

\paragraph{Proof.} With $\xi=\tau/(1+\tau)$, $\tau\in[0,\infty)$,
\begin{equation}
\mathcal T(\xi)-(1-\xi)\mathcal T(0)-\xi\mathcal T(1)=\frac{8\tau\,(C_1+C_2\tau)}{\Sigma_{90}\Sigma_2(1+\tau)Q(\tau)},\qquad
Q(\tau)=\Sigma_2\tau^2+(2+16\kappa+24\lambda+16\kappa^2+32\kappa\lambda)\tau+\Sigma_{90}^2,
\end{equation}
\begin{equation}
\begin{aligned}
C_1&=36\kappa^3+180\kappa^2\lambda+12\kappa^2+292\kappa\lambda^2+42\kappa\lambda+\kappa+156\lambda^3+35\lambda^2+2\lambda,\\
C_2&=36\kappa^3+180\kappa^2\lambda+12\kappa^2+288\kappa\lambda^2+42\kappa\lambda+\kappa+144\lambda^3+35\lambda^2+2\lambda.
\end{aligned}
\end{equation}
Every coefficient is non-negative, and $\xi=1$ follows by continuity.

\paragraph{Consequences.} (a)~\emph{Stripe threshold.} For $\Gamma<\Gamma_c$ both ends of the chord exceed $\chi_s$
[$\chi(\pi/2)-\chi_s=\Gamma_c-\Gamma$, $\chi(0)=2\chi_s$], so $\chi(\theta)>\chi_s$ for every $\theta$ and stripes are
stable to all modes on the critical circle; for $\Gamma>\Gamma_c$ the $\theta=\pi/2$ mode grows. Hence $\Gamma_c$ of
Eq.~\eqref{eq:threshold} is the threshold, and $\Gamma_c>0$ since $2\Sigma(2)-\Sigma(\sqrt2)=1+12\kappa+28\lambda$.
Also $\eta(\theta)>\eta_s$ for all $\theta$, because $\mathcal T(0)$ and $\mathcal T(1)$ both exceed $\rho\eta_s=1/(4\Sigma_2)$.
(b)~\emph{Cross-roll.} $\min_\theta\chi(\theta)=\min\{\chi(\pi/2),2\chi_s\}$.
(c)~\emph{Squares.} Adding Eq.~\eqref{eq:chord} at $\xi$ and $1-\xi$ gives
$\mathcal T(\xi)+\mathcal T(1-\xi)\ge\mathcal T(0)+\mathcal T(1)>\mathcal T(0)+1/(4\Sigma_2)$, i.e.,
$\eta(\theta)+\eta(\pi/2-\theta)-\eta_s-\eta(\pi/2)>0$, so the three-mode inequality
$3\Gamma+\eta(\theta)+\eta(\pi/2-\theta)-\eta_s-\eta(\pi/2)>0$ holds for every $\Gamma>0$.
(d)~$4\Sigma(2)-3\Sigma(\sqrt2)=1+20\kappa+52\lambda>0$, so $\Gamma_\times>0$.

\section{Envelope equation}\label{sec:nws}
This section derives the envelope equation~\eqref{eq:NWS} for modulated stripes and lists the terms omitted from it.

\paragraph{Stream function.} By the Helmholtz decomposition the critical manifold lies in the stream-function channel. A
stripe along $\hx$ with slowly varying envelope is
\begin{equation}
\psi=-ia(x,y,t)e^{ix}+\cc,\qquad \bP_1=\hz\times\nabla\psi=(i\partial_ya,\ a-i\partial_xa)e^{ix}+\cc .
\end{equation}
To leading order $\bP_1\simeq a\hy e^{ix}+\cc$. The field is exactly solenoidal for any slow $a$, so $\Pperp[\bP_1]=\bP_1$
holds exactly; the ansatz $a(y)\hy e^{ix}$ would not be divergence-free. The linear operator acts exactly on $\psi$,
$\mathcal L(\hz\times\nabla\psi)=\hz\times\nabla(\Lambda\psi)$, with $\Lambda$ acting as a Fourier multiplier.

\paragraph{Linear part and scalings.} Near $q=1$ the linear part is the Newell--Whitehead--Segel
operator~\cite{CrossHohenberg1993}, $\rho\Lambda-\Gamma\simeq
-\Gamma-4\rho(\partial_x-\tfrac i2\partial_y^2)^2$. With $\epsilon^2=\Gamma/\rho$ the scalings are $a=O(1)$,
$\partial_x\sim\epsilon$, $\partial_y\sim\epsilon^{1/2}$, and $\partial_t\sim\Gamma$. Below, ``relative order'' is
measured against the terms of size $\Gamma a$ retained in Eq.~\eqref{eq:NWS}.

\paragraph{Harmonics.} With $\nabla\times\bP_1=\nabla^2\psi$, $\hz\times\bP_1=-\nabla\psi$, and
$\omega'\equiv(\nabla^2+1)\psi$, which is a factor $\epsilon$ below $\psi$,
\begin{equation}
\mathbf N_2=\tfrac12\nabla\Big(|\nabla\psi|^2+\tfrac12\psi^2\Big)-\tfrac12\omega'\nabla\psi,
\end{equation}
where the rotation term $-\tfrac12(\nabla^2\psi)\nabla\psi=-\tfrac12\omega'\nabla\psi+\tfrac14\nabla\psi^2$ has been split.
For an unmodulated stripe $\psi=2\psi_0\cos x$ with constant $\psi_0$ this is $\psi_0^2\sin2x\,\hx$, the second harmonic of Eq.~\eqref{eq:P2}. The harmonics
are listed in Table~\ref{tab:nwsharmonics}.
\begin{table}[h]
\caption{Harmonics slaved to a modulated stripe: channel, size relative to $\bP_1$, and the order at which each feeds back on the
envelope equation.}
\label{tab:nwsharmonics}
\begin{tabular}{llll}
\hline\hline
Harmonic & Channel & Size & Feedback on $\partial_ta$\\
\hline
2 & longitudinal & $\epsilon$ & Newell--Whitehead--Segel order, the $\eta_s$ part of $\chi_s$\\
0 & transverse & $\epsilon^2$ & relative order $\epsilon$\\
0 & longitudinal & $\epsilon^{3/2}$ (from $\partial_y|a|^2$) & relative order $\epsilon$\\
\hline\hline
\end{tabular}
\end{table}
Both mean channels have symbol 1 at $q=0$, so the mean polarity is slaved locally. A longitudinal mean field has no projected
velocity and no curl; its rotation coupling $-\tfrac12\curlP[\bP_1](\hz\times\bP_0)$ is at relative order $\epsilon^{1/2}$
but longitudinal with respect to the carrier, and reaches the critical mode only at relative order $\epsilon$.

\paragraph{Envelope equation.} Reflection $y\to-y$ acts as $a(x,y)\to-a(x,-y)$ and forbids cubic terms with a single
$\partial_y$, so there is no contribution at relative order $\epsilon^{1/2}$. At Newell--Whitehead--Segel order the
solvability condition is Eq.~\eqref{eq:NWS}, with the cubic coefficient $\chi_s$ of Eq.~\eqref{eq:g}: an unmodulated
stripe has $\psi$ a pure cosine, and the transport produces only the stationary second harmonic \eqref{eq:P2}. The terms
omitted at relative order $\epsilon$ are the next terms of $\Lambda$, cubic terms carrying one $\partial_x$ or two
$\partial_y$ from the cubic saturation and the second-harmonic feedback, and the mean-polarity feedback.

\section{Zigzag boundary at the next order}\label{sec:zigzag}
This section derives Eq.~\eqref{eq:zigzag}, the transverse phase-diffusion coefficient of stripes including the leading
effect of the transport.

\paragraph{Three-mode reduction.} A transverse (zigzag) modulation of a stripe with wavevector $\bq_0=(q,0)$ and real amplitude
$a$ involves the two sidebands $\bk_\pm=(q,\pm\beta)$ with transverse wavenumber $\beta$, coupled by the resonance $2\bq_0=\bk_++\bk_-$. Linearizing the cubic
amplitude equations about the stripe gives the growth rate of the phase mode~\cite{CrossHohenberg1993,Hoyle2006},
\begin{equation}
\sigma_{\rm ph}(\beta)=\sigma_\perp\big((q^2+\beta^2)^{1/2}\big)-\big[g(\beta)-h(\beta)\big]a^2\equiv-D_\perp\beta^2+O(\beta^4),
\end{equation}
where $g$ is the cross-coupling coefficient between the stripe and a sideband and $h$ is the coefficient of the resonant
term; at $\beta=0$, $g=2\chi_s$ and $h=\chi_s$. With $\sigma_\perp=\Gamma-\rho(1-q^2)^2$, the linear part
contributes $-2\rho(q^2-1)\beta^2\simeq-4\rho\,\delta q\,\beta^2$, the Newell--Whitehead--Segel value.

\paragraph{Coefficients.} The cubic saturation gives $g=\Gamma(2+4\cos^2\theta)$ and $h=\Gamma(4\cos^2\theta-1)$, with $\theta$ the angle
between $\bk_\pm$ and $\bq_0$, so that $g-h=3\Gamma$ for every $\beta$: the cubic saturation does not contribute to $D_\perp$. The transport
parts follow from the steps of Secs.~\ref{sec:harmonics} and \ref{sec:solvability}, with the slaved harmonics at
$\bq_0+\bk_\pm$, $\bq_0-\bk_\pm$, and $2\bq_0$. Because the sidebands are off the critical circle, the quadratic forcing at these
harmonics also has a transverse part, which is inverted with the transverse symbol $\rho\Lambda$. At $q=1$,
\begin{equation}
\rho\,g_{\rm tr}(\beta)=\frac1{2\Sigma(2)}+\frac{\beta^2}2\Big[1-\frac{2+18\kappa+40\lambda}{\Sigma(2)^2}\Big]+O(\beta^4),\qquad
\rho\,h_{\rm tr}(\beta)=\frac1{4\Sigma(2)}+\beta^2\Big[1-\frac1{\Sigma(2)}\Big]+O(\beta^4),
\end{equation}
with $g_{\rm tr}(0)=2\eta_s$ and $h_{\rm tr}(0)=\eta_s$. The terms that do not vanish for large $\Sigma(2)$ come from the harmonic at
$\bq_0-\bk_\pm=(0,\mp\beta)$, whose damping is $\rho\Sigma(\beta)\simeq\rho$ (longitudinal part) and $\rho\Lambda(\beta)\simeq\rho$
(transverse part) regardless of $\kappa$ and $\lambda$. Its longitudinal part adds $3\beta^2/4$ to both $\rho\,g_{\rm tr}$ and
$\rho\,h_{\rm tr}$ and cancels in $g_{\rm tr}-h_{\rm tr}$. Its transverse part, a shear flow along $\hx$ that varies in $y$, adds
$-\beta^2/4$ to $\rho\,g_{\rm tr}$ and $+\beta^2/4$ to $\rho\,h_{\rm tr}$, which is the term 1 in the bracket below. Hence
\begin{equation}
D_\perp=4\rho\,\delta q-\frac{a^2}{2\rho}\Big[1+\frac{2(\kappa+4\lambda)}{\Sigma(2)^2}\Big],\qquad
\delta q_{\rm zz}=\frac{a^2}{8\rho^2}\Big[1+\frac{2(\kappa+4\lambda)}{\Sigma(2)^2}\Big],
\end{equation}
to leading order in $\delta q$.

\paragraph{Size of the shift.} With $a^2=[\Gamma-4\rho\,(\delta q)^2]/\chi_s$, the boundary in the scaled offset
$K=2\delta q\,(\rho/\Gamma)^{1/2}$ solves
\begin{equation}
K_{\rm zz}=\mathcal A\,(1-K_{\rm zz}^2),\qquad
\mathcal A=\frac{(\rho\Gamma)^{1/2}}{4\rho\,\{3\rho\Gamma+1/[4\Sigma(2)]\}}\Big[1+\frac{2(\kappa+4\lambda)}{\Sigma(2)^2}\Big].
\end{equation}
At fixed $\rho\Gamma$, $K_{\rm zz}\propto1/\rho$, which is of relative order $(\Gamma/\rho)^{1/2}$ as stated in
Sec.~\ref{sec:nws}. At fixed $\rho$, $\mathcal A$ is largest at $\Gamma=\eta_s/3$, where
$\mathcal A=[\Sigma(2)/48]^{1/2}[1+2(\kappa+4\lambda)/\Sigma(2)^2]/\rho$.

\section{Numerical methods}\label{sec:numerics}
All numerical solutions of Eq.~\eqref{eq:eom} use the lowest-order symbols~\eqref{eq:LambdaSigma} at $\kappa=0$,
$\lambda=0.5$, on periodic domains. Time-dependent solutions use a Fourier pseudospectral code; the steady stripes and
squares on the unbounded plane and their stability use the Dedalus spectral framework~\cite{Burns2020}. Lengths are in
units of $1/q_*$ and times in units of $T_a$.

\paragraph{Time-dependent solutions [Figs.~\ref{fig:model}(c)--(g), \ref{fig:wnl}(b),(c), \ref{fig:zigzag}(b), \ref{fig:crossroll}, and \ref{fig:far}].}
The box is periodic in both directions, with the 2/3 dealiasing rule for the nonlinear terms. The field is split into
its longitudinal and transverse parts, on which the linear terms are diagonal and are integrated exactly; the nonlinear terms
are advanced by the second-order exponential Runge--Kutta scheme (ETD2RK). The velocity $\bv$ is the transverse part of $\bP$.

Figures~\ref{fig:model}, \ref{fig:wnl}(b),(c), and \ref{fig:crossroll} use $128\times128$ Fourier modes and a time step of 0.05;
the noise in the initial conditions is a random field filtered at the pattern scale, with maximum $4.5\times10^{-3}$, and each
run ends when the pattern is stationary. For Fig.~\ref{fig:model} the box is $10\pi\times10\pi$ and the initial condition is
this noise about $\bP=0$; the run ends at $t=2300$ in stripes of wavenumber 1, and panels (e) and (f) are the first stored
times at which the rms of $|\bP|$ reaches 0.25 and 0.9 of its final value. These stripes are the state of
Fig.~\ref{fig:wnl}(c). The squares of Fig.~\ref{fig:wnl}(b) are the end state of a run in the same box started from the square
lattice $\bP=0.41\,(\hy\cos x-\hx\cos y)$ plus the noise.

The zigzag run of Sec.~\ref{sec:modulated} uses the same time step and noise with $192\times192$ modes, in a box that holds eight periods of the initial stripes. It is run to $t=4000$ and is not stationary at that time. Figure~\ref{fig:zigzag}(b) is the first stored time (states are stored every time unit) at which the share of spectral power in modes that depend on the coordinate along the initial stripes reaches 0.75.

For Fig.~\ref{fig:crossroll}
the box is $L_x\times10\pi$ with $L_x=10\pi/(1+\delta q)$, which holds five periods of stripes of wavenumber $1+\delta q$. The
initial condition is the steady stripe state at that wavenumber plus the noise. Panel~(b) of
Fig.~\ref{fig:crossroll} is the first stored time at which the share of spectral power in $y$-dependent modes reaches half its
final value, and panel~(c) is the state at the end of the run, to which the pattern relaxes after the cross-roll.

For Fig.~\ref{fig:far} the box is $20\pi\times20\pi$, with
$256\times256$ Fourier modes ($384\times384$ for $\rho<0.002$). The time step, set at every stored state, is at most 0.2 and is further limited
by an advective Courant number of 0.15 and by $0.5/\Gamma$ (the first runs used a fixed step $\min(0.02,0.5/\Gamma)$). The
initial condition is random noise at the pattern scale with amplitude 0.5, and each run lasts at least $\max(600,10/\Gamma)$ time units.

No run decays (the rms of $|\bP|$ at the end exceeds $10^{-3}$ in every run). End states are classified by the first of the following rules that holds.
(i)~Flock: polar order (the mean polarity $|\langle\bP\rangle|$ over the rms of $|\bP|$) above 0.5 and fewer than 0.05 point defects of charge $+1$ per area $(2\pi)^2$ (one squared critical wavelength).
(ii)~Squares: fourfold order of the power spectrum $S_4>0.9$ and twofold order $S_2<0.3$.
(iii)~Stripes: $S_2>0.5$ (with
defects unless $S_2>0.95$ and the spectrum changes by less than $3\times10^{-4}$ per unit time).
(iv)~Slowly evolving square patches: relative change of the spectrum
below $3\times10^{-3}$ per unit time with polar order below 0.1 and rms of $|\bP|$ above 0.7.
(v)~Turbulent: otherwise. Here $S_n=|\sum_{\bk}A_{\bk}e^{in\phi_{\bk}}|/\sum_{\bk}A_{\bk}$, with $A_{\bk}$ the power spectrum of $\bP$ and
$\phi_{\bk}$ the angle of $\bk$ ($\bk\ne0$). The polar order and the defect density are means, and the change of the spectrum a median, over the last 40\% of the stored states of each run (every third of them for the defect density); $S_2$, $S_4$, and the rms of $|\bP|$ are those of the final state. The last class is the remainder: it also holds nine runs at $\rho\le0.1$ and $\Gamma/\rho<1$ whose polarity is still small (rms of $|\bP|$ below 0.11) and slowly varying at the end of the run.

Movies~1 and 2 show every stored state of the runs of Figs.~\ref{fig:model} (every 4 time units, 576 frames) and
\ref{fig:crossroll} (every 5 time units, 476 frames, whole box), drawn as the panels of those figures with the color scale
set per frame. Movie~3 shows, side by side, one run of each of the five classes behind Fig.~\ref{fig:far}(a) (where squares and slow square
patches form one region) over $0\le t\le600$ (every 3 time
units, 201 frames; all five runs end at $t=600$), colored as Fig.~\ref{fig:far}(b),(c) with the saturation scale set per panel and
frame. The runs shown are those of panels (b) (turbulent) and (c) (flock) and, for squares ($\rho=1.8$, $\Gamma/\rho=0.18$), stripes
($\rho=0.3$, $\Gamma/\rho=0.1$), and slow square patches ($\rho=1.8$, $\Gamma/\rho=1.8$), the run with the smallest summed squared
distance to the other runs of its class in $(\log\Gamma/\rho,\log\rho)$.

\paragraph{Stripes and squares on the unbounded plane [Figs.~\ref{fig:wnl}(a) and \ref{fig:balloon}(b)].} Steady stripes of
wavenumber $1+\delta q$ are computed by Newton's method on one period with 24 Fourier modes, and steady squares on one square cell
with 24 modes in each direction. The stability of stripes is computed for Floquet--Bloch perturbations
$e^{i(\beta_x x+\beta y)}\mathbf u(x)$, with $\mathbf u$ periodic on the stripe period and Bloch wavenumbers $\beta_x$ along and $\beta$ across the
stripe wavevector ($\beta$ as in Sec.~\ref{sec:zigzag}); the stability of squares is computed for perturbations periodic on the square cell.

In Fig.~\ref{fig:wnl}(a) every second computed point is shown, together with every point at $\Gamma/\Gamma_c<0.1$. The numerical and leading-order amplitudes differ by less than
$5\times10^{-5}$ at $\rho=3$, $5\times10^{-6}$ at $\rho=10$, and $5\times10^{-7}$ at $\rho=30$. At these three values of
$\rho$ the perpendicular mode destabilizes the stripes, and the squares become stable, at
$\Gamma/\Gamma_c\approx1$ (computed points spaced by 0.058).

In Fig.~\ref{fig:balloon}(b) the stripes are computed at $\rho=3$ for $\rho\Gamma=0.004$ and $0.008$--$0.144$ (step 0.008), at
scaled offsets $K$ in steps of 0.083. The edges are the zero contours of bicubic interpolants of four indicators (each rescaled by its median magnitude and compressed by $\sinh^{-1}$): the long-wave
curvature of the growth rate of the translation branch along the wavevector (Eckhaus) and across it (zigzag), the largest growth
rate over Bloch wavenumbers with $\beta\ge0.5$ and any $\beta_x$ (cross-roll), and the growth rate of $\bP=0$ at the stripe wavenumber (neutral
stability).

\section{Data preparation}\label{sec:dataprep}
\begin{figure*}
\centering
\includegraphics[width=\textwidth]{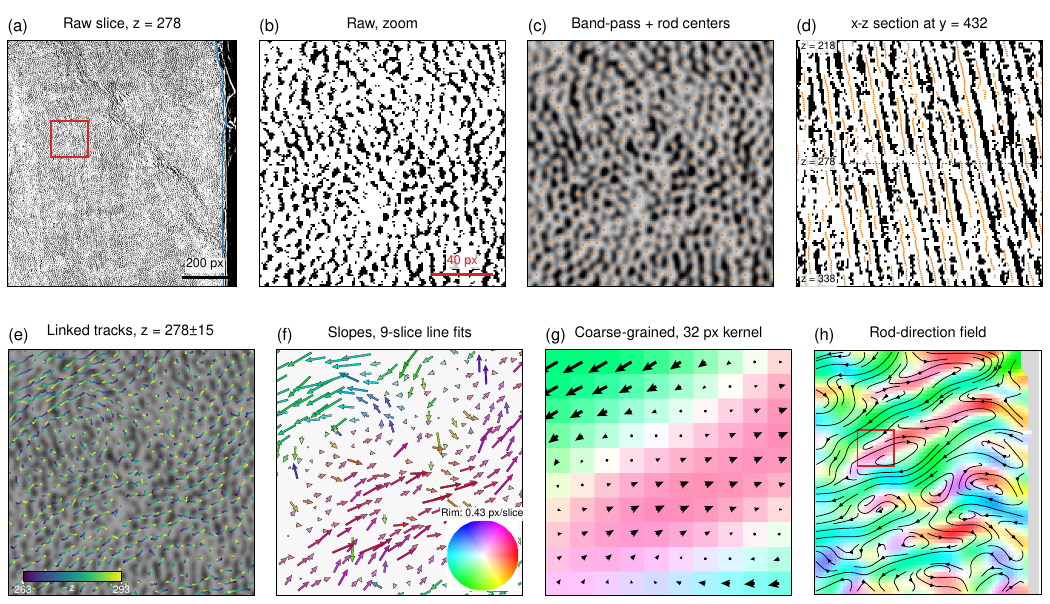}
\caption{Extraction of the rod-direction field, the gray wolf sample of Fig.~\ref{fig:data}, slice $z=278$ (mid-depth of
the slices with a valid field). (a)~Raw slice of the published stack; red box: the $160\times160$~px zoom of (b)--(g). (b)~Raw
slice, zoom. (c)~Band field (normalized-convolution low-pass minus trend, divided by local contrast) with the detected rod
centers (orange; band-field maxima, rod period 7.9~px). (d)~$x$--$z$ section of the raw stack along the middle row of the zoom
($y=432$, $z=218$--338 downward), with the rod centers within 2~px of the section plane; rods appear as tilted streaks.
(e)~Tracks linked slice to slice through the zoom, projected on the slice over $z=278\pm15$ and colored by depth.
(f)~Slope estimates $(dx/dz,dy/dz)$ at $z=278$ from nine-slice line fits; arrow length is proportional to the slope, and the color
key gives direction (hue) and magnitude (saturation, rim 0.43~px/slice, the 95th percentile of the field on this slice).
(g)~Field coarse-grained with the 32~px Gaussian kernel on the 16~px grid, zoom, same coloring, with arrows. (h)~The
coarse-grained field on the whole slice with its streamlines; red box: the zoom. Lengths in px.
}
\label{fig:extraction}
\end{figure*}

This section describes how the rod-direction field $\mathbf d(x,y,z)$ of Sec.~\ref{sec:data} is extracted from a tomography
stack and how its divergence is measured. The steps are shown for one sample in Fig.~\ref{fig:extraction}.

\paragraph{Domain and band field.} The stacks are adapted from Refs.~\cite{Guillen2026,NRDSdata}: all but the wild dog
stack are the published binary stacks, and the wild dog stack is the first 308 slices of the published gray-level
reconstruction, binarized slice by slice (a Gaussian trend at two rod periods is subtracted and the result thresholded at
zero). In each stack a simply connected enamel domain is segmented on a grid coarsened by a factor of 4
in each direction. The fraction of bright voxels is blurred (Gaussian, two rod periods) and thresholded at the minimum of its histogram below the enamel mode. The result is opened
morphologically, its largest three-dimensional component is kept and holes are filled, and the same is done after an erosion; at full resolution the largest component of
each slice is kept and its holes are filled. Inside the domain the intensity is low-pass filtered by a normalized-convolution
Gaussian (isotropic, gain 0.5 at the measured rod peak, $\sigma\approx1.5$--1.7~px). The band field is the low-pass field minus its
trend (trend scale two rod periods), divided by the local contrast.

\paragraph{Rod tracks and field.} Rod cross-sections are taken at the rod centers, the maxima of the band field (the bright phase).
The dark interrod vertices are not used, because they are not conserved when cells intercalate. The centers are linked from slice to
slice by mutual nearest neighbors, and straight lines fitted over sliding windows of nine slices give local estimates of the slope
$(dx/dz,dy/dz)$. Coarse-graining these estimates with a Gaussian kernel (16, 32, or 64~px) on a 16~px grid gives the field $\mathbf d$,
as for particle data in Ref.~\cite{Supekar2023}, where the kernel width is chosen larger than the particle spacing and smaller than
the collective structures. Here the rod spacing is about 8~px and the pattern period is of order $10^2$~px. Grid nodes outside the
domain or with low kernel weight are excluded. The fields keep a stack-wide mean slope (0.08, 0.14, and 0.13~px/slice in the lion, snow leopard, and wolf samples of Fig.~\ref{fig:data}), which may reflect a tilt of the scan axis or a mean motion of the cells; the two cannot be separated here. As a check of the tracking, fields built separately from the even- and odd-numbered tracks have a
correlation of 0.82--0.98 at the 32~px kernel in the nine samples, and a median of 86--98\% of the rod centers in a slice are
linked to the next slice.

\paragraph{Hodge decomposition.} In each slice the field is decomposed on the largest rectangle of valid nodes as
$\mathbf d=\nabla\phi+\hz\times\nabla\psi+\mathbf h$, with $\phi=\psi=0$ on the boundary and $\mathbf h$
harmonic~\cite{Bhatia2013}. The three parts are orthogonal (exactly so on the staggered grid used), so their squared norms sum
to that of $\mathbf d$ and define the divergence, curl, and harmonic shares quoted in the main text. In the three samples of
Fig.~\ref{fig:data} (lion, snow leopard, wolf) the divergence share (median over slices, as all shares here) is 4.7\%, 5.3\%, and 2.4\% at the 32~px kernel, the curl
share 78\%, 51\%, and 55\%, and the harmonic share, which includes the mean slope, 17\%, 40\%, and 43\%; the rectangle covers
89\%, 98\%, and 97\% of the valid nodes. The harmonic part is the part fixed by the values on the edge of the rectangle: it contains the mean slope and all
variation on scales larger than the rectangle, and its share grows with the kernel width.

\section{PDE-constrained fit}\label{sec:pdefit}
The fits of Fig.~\ref{fig:data} and Table~\ref{tab:pdefit} treat depth $z$ (slices) as time and require the discretized model to hold exactly (no noise
term). The unknowns are the model parameters, the initial state, and the boundary values at every level. They are chosen to
minimize the misfit between the model velocity $\bv$ and the measured field $\mathbf d$. The fitted parameters and rms relative
errors are in Table~\ref{tab:pdefit}.

\paragraph{Model in data units.} With $\mathbf Q=w\bP=\bv-\nabla p$ in px/slice and lengths in px, the transport
coefficient is 1 [as in Eq.~\eqref{eq:eom}], and Eq.~\eqref{eq:eom} with the lowest-order symbols~\eqref{eq:LambdaSigma}
reads
\begin{multline}
\partial_z\mathbf Q+b_0\mathbf Q+b_2\nabla^2\mathbf Q+b_4\nabla^4\mathbf Q
-b_\kappa\nabla(\nabla\cdot\mathbf Q)+b_\lambda\nabla\nabla^2(\nabla\cdot\mathbf Q)\\
+(\bv\cdot\nabla)\mathbf Q-\tfrac12\omega\,(\hz\times\mathbf Q)+b_3|\mathbf Q|^2\mathbf Q=0,
\qquad \nabla\cdot\bv=0,\qquad \omega=\partial_xv_y-\partial_yv_x .
\label{eq:pdefit-model}
\end{multline}
With the length $\ell=1/q_*$ in px and the times $T_0$, $T_g$, $T_a$ of Eqs.~\eqref{eq:eom-phys} and \eqref{eq:times} in slices
($\mathbf Q=(\ell/T_a)\bP$ with $\bP$ in units of $P_s$),
\begin{equation}
\begin{gathered}
b_0=\frac1{T_0}-\frac1{T_g},\quad b_2=\frac{2\ell^2}{T_0},\quad b_4=\frac{\ell^4}{T_0},\quad
b_\kappa=\frac{2(1+\kappa)\ell^2}{T_0},\quad b_\lambda=\frac{(\lambda-1)\ell^4}{T_0},\quad b_3=\frac{T_a^2}{\ell^2T_g}.
\end{gathered}
\end{equation}
The fitted parameters are $\ln\ell$, $\ln T_0$, $\ln(\Gamma/\rho)=\ln(T_0/T_g)$, and $\ln(\rho\Gamma)=\ln(b_3\ell^2/T_0)$, so that
$\ell$, $T_0$, $\Gamma$, and $\rho$ are positive and $T_g$, $T_a=\ell(b_3T_g)^{1/2}$, $\Gamma=T_a/T_g$, and $\rho=T_a/T_0$ are
always defined. $\kappa$ and $\lambda$ are fitted as well, within the ranges $\kappa\ge0$ and $0<\lambda<1$ of
Eq.~\eqref{eq:LambdaSigma} (hard bounds $\kappa\ge0$, $10^{-3}\le\lambda\le0.999$). The transport terms (coefficient 1 and
the corotation $\tfrac12$) are held fixed. $b_0$, $b_2$, $b_4$, $b_3$, $b_\kappa$, $b_\lambda$ follow from the six parameters.

\paragraph{Data.} The 32~px field $\mathbf d$ (Sec.~\ref{sec:dataprep}) is interpolated (trilinear) onto a 16~px grid in planes of
constant $z$ (scan frame), at levels every 5 slices. Cells with valid data at level $k$ form the set $M_k$. The mean $\bar{\mathbf d}$ of
$\mathbf d$ over all valid cells and levels (the stack-wide mean slope of Sec.~\ref{sec:dataprep}; Table~\ref{tab:pdefit}) is
subtracted from the data, and $\mathbf Q$ is advected by $\bv+\bar{\mathbf d}$: the term $(\bar{\mathbf d}\cdot\nabla)\mathbf Q$ is
added to Eq.~\eqref{eq:pdefit-model}, and $\bv$ is compared with $\mathbf d-\bar{\mathbf d}$. Below, $\mathbf d$ stands for
$\mathbf d-\bar{\mathbf d}$.

\paragraph{Discretization.} A staggered (MAC) grid~\cite{HarlowWelch1965} is used: $p$ and the data at cell centers, $Q_x$ on $x$-faces, and $Q_y$ on
$y$-faces. On each face grid $\nabla^2$ is the five-point Laplacian and first derivatives are central.
$\nabla(\nabla\cdot)$ and $\nabla\nabla^2(\nabla\cdot)$ are compositions of face-to-center and center-to-face differences. The nonlinear
terms use four-point averages between the two face grids, with $\omega$ on cell corners averaged to faces. The model $\bv$ at a cell center
is the average of its two faces and is compared with $\mathbf d$ there, without smoothing on the model side. Time stepping is BDF2 (BDF1
for the first step) with all terms at the new level. Each step is solved by a chord Newton iteration (sparse LU, refactorized when the
correction decreases by less than half) to a relative tolerance $10^{-10}$.

\begin{figure}
\centering
\includegraphics[width=8.6cm]{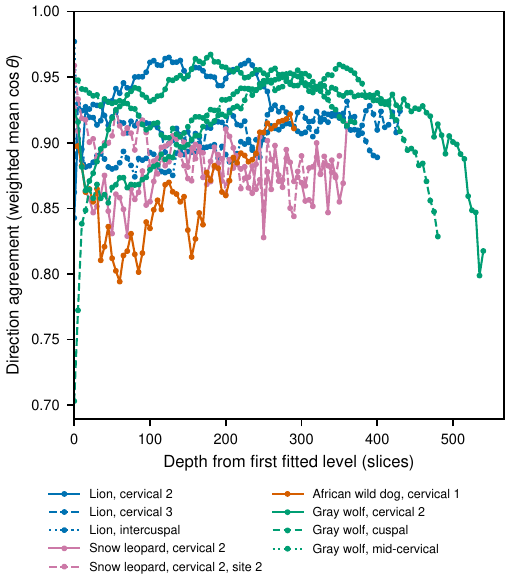}%
\caption{Direction agreement $A$ of the fit [Eq.~\eqref{eq:direction}] at each level against depth from the first fitted level
(16~px grid, levels every 5 slices; $\mathbf d$ with the mean slope removed), for the nine samples of Table~\ref{tab:pdefit}
(color: species; line style: sample; samples named as in the table, without the etching note).
}
\label{fig:direction}
\end{figure}

\paragraph{Domain, controls, and cost.} Step $k$ (to level $k+1$) is imposed on the cells $R_k$ whose $7\times7$ neighborhood (the stencil
reach) lies in $M_{k-1}\cap M_k\cap M_{k+1}$ ($M_0\cap M_1$ for the first step), and on the faces between two $R_k$ cells; the state there is solved for. The fit uses the
longest run of consecutive levels with at least 40 cells in $R_k$. At level $k$ the steps reach the cells $A_k$ (the $7\times7$
neighborhood of $R_{k-1}$, with $R_k$ and $R_{k+1}$; at level 0 that of $R_0$). The state is carried on $A_k$ widened by one cell,
so that $\bv$ is defined on every cell of $A_k$; every location there that is not solved for is a free control at every level, which
makes the initial and boundary values unknowns. At level 0, $\mathbf Q$ is a control on its whole support and $p$ is solved from
$\nabla\cdot\bv=0$ on $R_0$. The cost is
\begin{equation}
J=\frac{\sum_k\|\bv_k-\mathbf d_k\|^2_{R_{k-1}}+\alpha\sum_k\|\bv_k-\mathbf d_k\|^2_{A_k\setminus R_{k-1}}}{\sum_k\|\mathbf d_k\|^2_{R_{k-1}}},
\end{equation}
where the subscript names the cells summed over ($R_0$ in place of $R_{-1}$ at level 0). The first term is the misfit on the observed
cells. The second ties the controls to the data through the model velocity on the other cells of $A_k$ that hold data. It acts on
$\bv=\mathbf Q+\nabla p$ and not on $\mathbf Q$, so the gradient part of $\mathbf Q$ at the controls, which is not observed, is not pulled
toward the data; it is set only by its effect on the solved cells. We use $\alpha=1$, which weights each penalized cell like an observed
one. The fit minimizes $J+R$, with the regularization $R$ below. The reported rms relative error is the square root of the first term of $J$,
$\big(\sum_k\|\bv_k-\mathbf d_k\|^2_{R_{k-1}}/\sum_k\|\mathbf d_k\|^2_{R_{k-1}}\big)^{1/2}$.
Because the rms error does not separate errors in direction from errors in amplitude, we also report the direction agreement
\begin{equation}
A=\frac{\sum|\mathbf d|^2\cos\theta}{\sum|\mathbf d|^2},\qquad \cos\theta=\frac{\bv\cdot\mathbf d}{|\bv||\mathbf d|},
\label{eq:direction}
\end{equation}
summed over the cells $R_{k-1}$, per level or over all levels: the mean cosine of the angle between model and measured flow,
weighted by the measured squared speed ($A=1$ for parallel fields, $A=0$ for no agreement on average). It is shown against depth
in Fig.~\ref{fig:direction} and over all levels in Table~\ref{tab:pdefit}.

\paragraph{Regularization.} The three times are kept short compared with the depth span $Z$ (slices) of the fitted levels by
\begin{equation}
R=\tfrac12\Big[\Big(\frac{T_0}{Z}\Big)^2+\Big(\frac{T_g}{Z}\Big)^2+\Big(\frac{T_a}{Z}\Big)^2\Big],
\end{equation}
so that the fitted dynamics act within the observed depth range. No other constraint is placed on the parameters.

\paragraph{Optimizer.} The unknowns are scaled: $\mathbf Q$ controls by the rms of $\mathbf d$, $p$ controls by that times the grid
spacing, and the six parameters not at all. $J+R$ is minimized by
Levenberg--Marquardt-damped Gauss--Newton, as in incremental four-dimensional variational data assimilation~\cite{Courtier1994}, with
the linearized problem solved inexactly (truncated Gauss--Newton~\cite{Gratton2007}). Each outer iteration solves the damped
linearized least-squares problem by LSQR~\cite{Paige1982} (at most 100
iterations) with tangent-linear and adjoint products of the discrete scheme, computed from the stored LU factorizations of the steps. The
damping starts at $10^{-2}$, is multiplied by 10 when a step does not decrease $J+R$ (at most six attempts per iteration), and divided by 3 after an accepted
step; the bounds on $\kappa$ and $\lambda$ are imposed by projection. The iteration stops when the rms relative error has decreased by
less than 2\% (relative) over the last 20 outer iterations, when no damped step decreases $J+R$, or after 200 outer iterations.
All fits of Table~\ref{tab:pdefit} stopped by the first criterion, after 18--56 outer iterations.

\paragraph{Start.} The fit is done on the 16~px grid in three stages, each started from the result of the previous one.
(i)~With $\kappa=0$ and $\lambda=0.5$ fixed and $R$ multiplied by 4.5, three soft lower bounds are added to the cost, each as
$\tfrac12[W\varsigma\ln(1+e^{u/\varsigma})]^2$ ($\varsigma=0.05$, $W=3\sqrt2$) with $u=\ln(0.1/\rho)$, $u=\ln(10^{-3}\Gamma_c/\Gamma)$
($\rho\Gamma_c=5/36$ at these $\kappa$, $\lambda$), and $u=-2(q_{\rm d}\ell-1)(\rho/\Gamma)^{1/2}$, where $q_{\rm d}$ is the
power-weighted mean of $|\mathbf k|$ of the radial power spectrum of $\mathbf d$ within a factor 1.5 of its peak. The start takes
$\ell=1/q_*$ at the peak of the ring-summed power spectrum of $\mathbf d$ (summed over levels and both components), $T_0=T_g=0.05Z$,
$\Gamma=0.1\,\Gamma_c$, and the data as the controls. This stage stops when the projected gradient falls below $0.1(J+R)$ at the
initial damping and $J+R$ has decreased by less than 0.5\% (relative) over five iterations (after at least ten iterations), when no damped step decreases the cost, or
after 100 outer iterations, with LSQR limited to 60 iterations.
(ii)~For the lion cervical~2, African wild dog, and gray wolf cervical~2 samples only, stage~(i) is repeated with $R$ at its final weight, for 4--13
outer iterations. (iii)~Finally, $\kappa$ and $\lambda$ are fitted (starting from $\kappa=0$, $\lambda=0.5$) with the soft bounds removed, $R$ at its final
weight, and the optimizer settings above; for the three samples of stage~(ii) the window of the stopping test includes the
iterations of that stage.

\paragraph{Checks.} On a six-step coarse problem (the lion sample), with the $\alpha$ term of $J$ included, the controls perturbed off the data,
and the models of stages (i) and (iii), the adjoint gradient matches central finite differences of $J$ to within a relative error of $7\times10^{-9}$ (step $10^{-6}$), the
tangent-linear map matches finite differences to within $2\times10^{-9}$ (each parameter column separately to within $2\times10^{-8}$), the
dot-product test between tangent-linear and adjoint holds to within $5\times10^{-15}$, and $\max|\nabla\cdot\bv|=2\times10^{-17}$ on the
solved cells. The five-point operators converge at
second order on a smooth test function.

Movies~4--12 show the data $\mathbf d$ (mean slope removed), the model field $\bv$, and their difference $\bv-\mathbf d$ at every fitted level for the samples of Table~\ref{tab:pdefit}, in the order of its rows (Movies~4--6: the lion, snow leopard, and wolf samples of Fig.~\ref{fig:data}). The coloring is that of Fig.~\ref{fig:data},
on one scale per movie (95th percentile of $|\mathbf d|$ over all levels). Each frame gives the depth of the level relative to the middle of the stack and the error on that level and over all levels.

\begin{table*}
\caption{PDE-constrained fits of the enamel samples, molar enamel of a lion, a snow leopard, an African wild dog, and
a gray wolf (region of the published scan; etched: surface etched for 30~s in 10\% HCl before scanning~\cite{Guillen2026}).
The first three rows are the samples of Fig.~\ref{fig:data}. 16~px grid, levels every 5 slices; scan frame;
penalty $\alpha=1$. Coefficients of Eq.~\eqref{eq:pdefit-model}: $b_0$ (slice$^{-1}$), $b_2$ (px$^2$/slice), $b_4$ (px$^4$/slice),
$b_3$ (slice/px$^2$). Mean slope $\bar{\mathbf d}=(\bar d_x,\bar d_y)$ (px/slice), removed from the data. Parameters: $\ell=1/q_*$ (px), $T_0$,
$T_g$, $T_a$ (slices), $\kappa$, and $\lambda$. Rescaled: $\Gamma=T_a/T_g$, $\rho=T_a/T_0$. Last two columns: rms
relative error of the model velocity at the end of the fit and direction agreement $A$ [Eq.~\eqref{eq:direction}] over all levels. In the lion intercuspal sample all three times, and in the gray wolf
mid-cervical sample $T_a$, are shorter than the level spacing of 5 slices; $\lambda$ of the gray wolf cuspal sample is at its
bound 0.999, and $\kappa$ is at its bound 0, or within $10^{-7}$ of it, in the rows that list 0.000. The fits are not converged and the fitted values are not unique; they are not estimates of tissue
parameters and are reported to document the comparison.}
\label{tab:pdefit}
\centering
\setlength{\tabcolsep}{3pt}
\resizebox{\textwidth}{!}{%
\begin{tabular}{lrrrrrrrrrrrrrrcc}
\hline\hline
 & \multicolumn{4}{c}{Coefficients} & \multicolumn{2}{c}{Mean slope} & \multicolumn{6}{c}{Parameters} & \multicolumn{2}{c}{Rescaled} & rms rel. & Direction\\
Sample & $b_0$ & $b_2$ & $b_4$ & $b_3$ & $\bar d_x$ & $\bar d_y$ & $\ell$ & $T_0$ & $T_g$ & $T_a$ & $\kappa$ & $\lambda$ & $\Gamma$ & $\rho$ & error & agreement\\
\hline
Lion, cervical 2 & $-2.0\times10^{-2}$ & 111 & $1.3\times10^{5}$ & 0.00960 & 0.067 & $-0.037$ & 49.2 & 43.5 & 23.4 & 23.3 & 0.000 & 0.307 & 0.996 & 0.535 & 0.409 & 0.951\\
Snow leopard, cervical 2 (etched) & $8.1\times10^{-3}$ & 396 & $7.9\times10^{5}$ & 0.0127 & $-0.13$ & $-0.049$ & 63.4 & 20.3 & 24.3 & 35.2 & 0.025 & 0.466 & 1.45 & 1.73 & 0.555 & 0.876\\
Gray wolf, cervical 2 (etched) & $-2.6\times10^{-2}$ & 63.4 & 34991 & 0.954 & $-0.096$ & 0.089 & 33.2 & 34.8 & 18.3 & 139 & 0.182 & 0.469 & 7.58 & 4.00 & 0.509 & 0.934\\
Lion, cervical 3 (etched) & $-1.1\times10^{-2}$ & 319 & $7.3\times10^{5}$ & 0.00307 & 0.21 & $-0.02$ & 67.7 & 28.8 & 22.1 & 17.6 & 0.002 & 0.491 & 0.799 & 0.613 & 0.523 & 0.914\\
Lion, intercuspal & $4.3\times10^{1}$ & $2.3\times10^{5}$ & $3.1\times10^{8}$ & $8.8\times10^{-7}$ & 0.069 & $-0.29$ & 51.9 & 0.0230 & 1.33 & 0.0560 & 0.000 & 0.482 & 0.0421 & 2.43 & 0.502 & 0.901\\
Snow leopard, cervical 2 (etched), second site & $-2.2\times10^{-2}$ & 515 & $1.4\times10^{6}$ & 0.00378 & $-0.11$ & $-0.021$ & 73.8 & 21.1 & 14.5 & 17.3 & 0.000 & 0.493 & 1.19 & 0.818 & 0.544 & 0.895\\
African wild dog, cervical 1 (etched) & $-1.3\times10^{-2}$ & 158 & $2.3\times10^{5}$ & 0.00859 & $-0.061$ & 0.034 & 54.0 & 37.0 & 24.8 & 24.9 & 0.000 & 0.404 & 1.01 & 0.674 & 0.590 & 0.862\\
Gray wolf, cuspal & $-1.4\times10^{-2}$ & 32.0 & 17127 & 0.272 & 0.26 & $-0.019$ & 32.7 & 67.0 & 34.2 & 99.8 & 0.000 & 0.999 & 2.92 & 1.49 & 0.485 & 0.918\\
Gray wolf, mid-cervical & $2.2\times10^{-2}$ & 109 & 81869 & $2.3\times10^{-5}$ & 0.17 & 0.08 & 38.8 & 27.7 & 73.4 & 1.59 & 0.021 & 0.857 & 0.0217 & 0.0574 & 0.455 & 0.929\\
\hline\hline
\end{tabular}}
\end{table*}

\end{document}